\documentclass[reprint,aps,prb,amsmath,amssymb,superscriptaddress,floatfix]{revtex4-2}
\usepackage{braket}
\usepackage{graphicx}
\usepackage{booktabs}
\usepackage[colorlinks=true,allcolors=blue]{hyperref}

\allowdisplaybreaks

\makeatletter\def\p@subsection{\thesection.}\makeatother

\begin{document}

\title{Momentum-Space Hierarchy of Exceptional-Point Singularities in Non-Hermitian Harper Rings}

\author{Zheng Wei}
\affiliation{Center for Advanced Quantum Studies, School of Physics and Astronomy, Beijing Normal University, Beijing 100875, China}
\affiliation{Key Laboratory of Multiscale Spin Physics (Ministry of Education), Beijing Normal University, Beijing 100875, China}

\author{Xin-Ran Ma}
\affiliation{Center for Advanced Quantum Studies, School of Physics and Astronomy, Beijing Normal University, Beijing 100875, China}

\author{Fei Yang}
\email{yang1905fd@163.com}
\affiliation{School of Physics and Electronic Information, Yunnan Normal University, Kunming 650500, China}

\begin{abstract}
Non-Hermitian exceptional points (EPs) are marked by higher-order Green's-function pole divergences and fractional-power splitting under weak perturbations, traditionally attributed solely to EP order. In non-Hermitian Harper rings, we find that when a periodic potential drives only unidirectional hopping in momentum space, multiple level pairs across different band gaps coalesce simultaneously into second-order EPs. Yet superposing local Green's functions with periodic spatial phase weights yields a clear contrast on reversing the phase sign: one sign shows double poles at all EPs, whereas the opposite keeps only one double pole and reduces the rest to first-order poles. Each gap's momentum-space hopping length governs this contrast: a longer hopping length requires higher-order periodic phase weighting to retain a double pole, raises the splitting exponent under weak periodic perturbations stepwise from square-root to linear and higher powers, and leaves these EPs progressively less sensitive. With bidirectional hopping enabled, coordinated internal-parameter tuning preserves the entire complex spectrum while eliminating a target double pole via coherent cancellation of forward and backward paths; this provides a route to multi-EP control in optical microcavities and active circuits.
\end{abstract}

\maketitle

\section{Introduction}\label{sec:intro}

In open classical and quantum systems with gain and loss or asymmetric couplings, eigenvalues and eigenstates of a non-Hermitian Hamiltonian can coalesce simultaneously to form an exceptional point (EP) with a defective Jordan-block structure~\cite{Heiss2012,Miri2019,Bergholtz2021}. Unlike Hermitian degeneracies with complete orthogonal eigenstates, an EP exhibits two hallmark physical signatures: in the frequency domain, rather than an ordinary first-order Lorentzian pole, the Green's function develops a sharp second- or higher-order pole divergence that amplifies near-resonance responses and perturbative frequency shifts~\cite{Pick2017,Hodaei2017,Wiersig2023}, subject to noise-amplification bounds from eigenstate nonorthogonality~\cite{WangVahala2020,LoughlinSudhir2024,ZhengChong2025}; under weak generic external perturbations, a second-order EP splits proportionally to the square root of the perturbation strength, far steeper than linear Hermitian splitting. Both signatures were traditionally attributed solely to EP order.

However, recent advances have reshaped this view from two sides. In frequency-domain linear responses, tuning the spatial overlap of excitation and detection profiles with the Jordan chain switches a given EP between higher-order and first-order poles~\cite{Hashemi2022,LuMa2026}, while for a given spatial profile the leading pole strength and leading splitting under a same-profile perturbation are governed jointly by the same adjugate-matrix term~\cite{BidSchomerus2025}. On the perturbative splitting side, analytical studies and numerical conjectures show that vanishing matrix elements in the Jordan basis can close lower-order couplings, causing the splitting exponent to depart from the standard fractional law and depend on the perturbation direction~\cite{MaEdelman1998,SeyranianKirillovMailybaev2005,Grom2025,WangYan2025,Mandal2026}. Yet existing criteria evaluate local modal overlaps or adjugate matrix elements at individual EPs one by one; in multi-gap periodic lattices hosting multiple same-order EPs simultaneously, how microscopic scattering unifies higher-order pole divergences and splitting exponents across energy gaps remains an open question.

In periodic non-Hermitian lattices, nonreciprocal couplings and complex modulations reshape complex energy spectra and bulk-boundary behaviors~\cite{Hatano1996,Yao2018,Okuma2020,Zhang2020,Bergholtz2021}; across Bragg energy gaps opened by periodic on-site potentials~\cite{Harper1955,Hofstadter1976,Aubry1980}, these non-Hermitian ingredients drive level pairs to coalesce into multiple second-order EPs~\cite{Longhi2010PRA,Shao2022}. When multiple EPs of the same order coexist across different energy gaps of a periodic lattice, do they still exhibit identical Green's-function pole orders and level-splitting exponents under a common spatial probe or weak perturbation? How is the behavior at each gap linked to the Bragg-scattering process that opens it? Furthermore, beyond switching external excitation and detection schemes, can one eliminate the higher-order pole divergence at a selected EP solely by tuning internal lattice parameters, without shifting the complex spectrum or destroying the EP?

To answer these questions, we study a one-dimensional non-Hermitian Harper lattice ring with nonreciprocal hopping and a periodic complex on-site potential. Through exact real-to-momentum-space Fourier duality~\cite{Longhi2019,Jiang2019,LiuZhouChen2021}, the potential maps onto directed momentum-space hopping; bypassing sensitive generalized eigenstates, we work directly with weighted sums of local Green's functions. When the periodic potential drives only unidirectional hopping in momentum space, level pairs across multiple gaps coalesce simultaneously into second-order EPs. Yet superposing these local Green's functions with periodic spatial phase weights yields a clear contrast on reversing the sign of the spatial phase: one sign shows sharp double poles at all EPs, while the opposite retains only one double pole and reduces the rest to first-order poles. Each gap's momentum-space hopping length governs this contrast: a longer hopping length demands higher-order periodic phase weighting to keep a double pole, and under a weak periodic perturbation the splitting exponent rises stepwise from square-root to linear and higher powers, so these EPs become progressively less sensitive---some harder to split than Hermitian degeneracies. Interestingly, this hopping length shares its origin with the perturbation order opening each gap in a weak-potential Hermitian lattice. With bidirectional hopping enabled, coordinated internal-parameter tuning---without changing external excitation or detection profiles---eliminates a target double pole via coherent cancellation of forward and backward paths while preserving all complex eigenvalues and the EP itself. In the weak bidirectional-hopping regime under a weak periodic perturbation, competing backward-hopping-assisted and higher-order perturbation paths drive a square-root-to-higher-order crossover and, when these two paths carry opposite signs, induce a re-entrant second-order EP at finite perturbation strength where real splitting switches to complex-conjugate splitting. These results clarify how momentum-space hopping governs multi-EP frequency-domain divergences and perturbative sensitivity across gaps, and provide a spectrum-preserving interference route to multi-EP control in optical microcavities and nonreciprocal active circuits.

The remainder of this paper is organized as follows: Sec.~\ref{sec:model} introduces the Harper lattice ring, weighted local Green's functions, and the momentum-space forward- and backward-path picture; Sec.~\ref{sec:onepath} analyzes simultaneous multi-EP coalescence, the pole-order criterion, and higher-order splitting under unidirectional hopping; Sec.~\ref{sec:twopaths} examines spectrum-preserving path cancellation, splitting crossovers, and re-entrant second-order EPs under bidirectional hopping; Sec.~\ref{sec:summary} summarizes the general principles, extensions, outlook, and experimental scheme; and Appendices~\ref{app:A}--\ref{app:D} give the analytical proofs.

\section{Model and momentum-space representation}\label{sec:model}

\subsection{Lattice ring and local Green's functions}\label{sec:model-setup}

We consider a one-dimensional closed tight-binding lattice ring with generally unequal forward and backward hopping amplitudes (nonreciprocal hopping~\cite{Hatano1996}), a synthetic Aharonov--Bohm flux $\Phi$ threading the closed lattice ring (referred to below simply as the magnetic flux $\Phi$), and a periodically modulated complex on-site potential at each site. Compared with directly tracking the coalescence of complex energy eigenvalues, site-resolved local Green's functions are more accessible experimentally: linearly superposing a single set of site-by-site measurements with spatial phase weights yields the frequency-domain response at any spatial Fourier order.

To cover general hopping step sizes $\pm a$ coprime to the site number $N\ge 3$ [$\gcd(a,N)=1$, ensuring that all sites connect into a single closed cycle along the hopping step] as well as bond-dependent couplings, we write the tight-binding Hamiltonian of the closed lattice ring as
\begin{equation}\label{eq:Hsingle}
\begin{aligned}
\hat H(\Phi)&=\sum_x\alpha_x e^{ia\Phi/N}\ket{x}\bra{x+a}\\
&\quad+\sum_x\eta_x e^{-ia\Phi/N}\ket{x+a}\bra{x}+\sum_x v_x\ket{x}\bra{x}.
\end{aligned}
\end{equation}
Here the site coordinate $x$ is taken modulo $N$, the complex forward and backward hopping amplitudes $\alpha_x,\eta_x$ on each bond may vanish, and both the on-site potential $v_x$ and the magnetic flux $\Phi$ may take arbitrary complex values. For the momentum-space Bragg-scattering analysis below, we focus on uniform non-Hermitian Harper lattice rings ($\alpha_x\equiv\alpha,\ \eta_x\equiv\eta$) with a commensurate periodic on-site potential $v_x=\beta u_x+\gamma u_x^{-1}$, where $\beta$ and $\gamma$ are the forward and backward potential amplitudes, $u_x=\omega^{bx}$ with $\omega=e^{i2\pi/N}$, and $\gcd(b,N)=1$. Reordering sites along the hopping step shows that the lattice geometry enters physical observables only through the effective commensurability parameter $\mu\equiv ab\bmod N$ and the total flux phase $a\Phi$; because $\gcd(b,N)=1$, this $N$-site closed ring represents a single supercell of an infinite period-$N$ commensurate lattice, with $a\Phi$ acting as the supercell Bloch quasimomentum. In the Hermitian limit with odd $N$ and nonzero hopping and potential, sweeping a real flux traces out $N$ real bands separated by $N-1$ internal gaps; introducing non-Hermitian parameters allows these bands to touch or coalesce in the complex plane. We denote the single-bond hopping product by $w\equiv\alpha\eta$ and the potential-amplitude product by $V^2\equiv\beta\gamma$: when $\gamma=0$, the on-site potential reduces to a single complex exponential driving purely unidirectional Bragg scattering; when $\beta,\gamma>0$, it corresponds to a cosine potential with an imaginary phase shift; and setting $\eta=\alpha^*$ and $\gamma=\beta^*$ at real $\Phi$ recovers the Hermitian Harper lattice ring.

Given a diagonal spatial weight matrix $D=\mathrm{diag}(D_0,\dots,D_{N-1})$, we linearly superpose the site-resolved local Green's functions $\bra{x}(z-\hat H)^{-1}\ket{x}$ at complex frequency $z$ (for experimental extraction, see Sec.~\ref{sec:summary}) with weights $D_x$ to define the weighted sum of local Green's functions,
\begin{equation}\label{eq:resp}
\begin{aligned}
R_D(z)&\equiv\mathrm{tr}\bigl[D(z-\hat H)^{-1}\bigr]=\sum_x D_x\bra{x}(z-\hat H)^{-1}\ket{x}\\
&=\frac{G_D(z)}{P(z,\Phi)},\qquad G_D(z)\equiv\mathrm{tr}\bigl[D\,\mathrm{adj}(z-\hat H)\bigr],
\end{aligned}
\end{equation}
where $P(z,\Phi)\equiv\det(z-\hat H)$ is the characteristic polynomial and $\mathrm{adj}(M)$ denotes the adjugate matrix (the transpose of the cofactor matrix). When an eigenvalue $z_*$ forms a second-order EP, the higher-order divergence of $R_D(z)$ near $z_*$ is quantified by the double-pole coefficient $C_{-2}\equiv\lim_{z\to z_*}(z-z_*)^2 R_D(z)$: for $C_{-2}\ne 0$ the response exhibits a second-order super-Lorentzian divergence, whereas for $C_{-2}=0$ the double pole is eliminated and the response reduces to a pole of at most first order.

\begin{figure*}[t]\centering
\includegraphics[width=16.0cm]{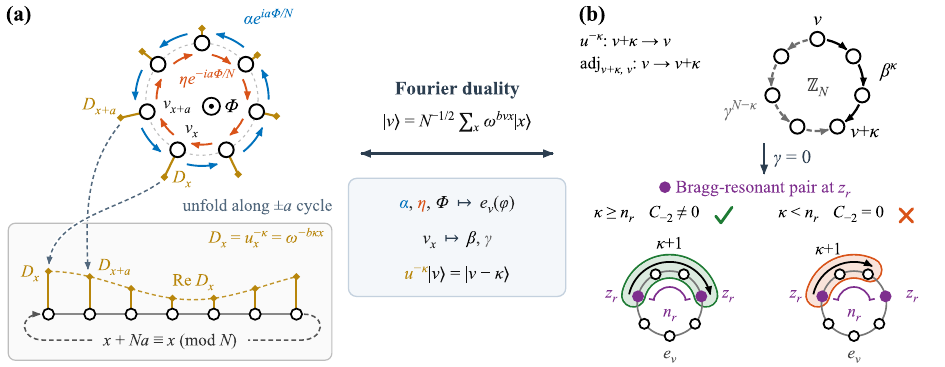}
\caption{Real-space lattice construction, Fourier duality, and momentum-space Bragg-scattering paths of the nonreciprocal Harper lattice ring. (a) Upper: closed lattice ring ordered along hopping steps $\pm a$, with outer blue counterclockwise and inner orange clockwise arrows representing forward and backward nonreciprocal hoppings, on-site potential $v_x$, central magnetic flux $\Phi$, and gold diamond-tipped radial segments whose lengths indicate $\operatorname{Re}D_x$ for the spatial weight $D_x=u_x^{-\kappa}$. Lower: unfolded periodic chain with dashed closure arrows and $\operatorname{Re}D_x$ cosine envelope. Central double-headed arrow and mapping box summarize the real-to-momentum-space Fourier duality. (b) Periodic Brillouin zone of $N$ discrete momentum states (drawn as a circle): the upper ring shows the sum of forward (black solid arc, $\beta^\kappa$) and backward (gray dashed arc, $\gamma^{N-\kappa}$) Bragg-scattering paths from $\nu$ to $\nu+\kappa$ [Eq.~\eqref{eq:C2kappa}]; the lower pair of rings illustrates unidirectional scattering ($\gamma=0$), where purple dots mark the pair of momentum states of equal energy at $z_r$ separated by momentum-space hopping length $n_r$ at the reference phase (Sec.~\ref{sec:onepath-select}), so the left green $(\kappa+1)$-state forward-path interval ($\kappa\ge n_r$) encloses both states to retain a double pole ($C_{-2}\ne 0$), whereas the right orange interval ($\kappa<n_r$) covers at most one state and eliminates the double pole ($C_{-2}=0$). The seven-site ring and step counts shown are schematic.}\label{fig:1}
\end{figure*}

An equal-weight sum of local Green's functions across all sites ($D=\hat I$) reduces identically to $P'(z,\Phi)/P(z,\Phi)$, where higher-order divergences cancel at every multiple root to leave only first-order poles; observing and controlling higher-order poles therefore requires spatially nonuniform weights. Because $\gcd(b,N)=1$, any diagonal spatial weight decomposes uniquely into the uniform term and $N-1$ spatial Fourier weights $D_x=u_x^{-\kappa}=e^{-i2\pi b\kappa x/N}$, where $1\le\kappa\le N-1$ labels the spatial Fourier order (modulo $N$, $\kappa=N-1$ corresponds to the fundamental forward harmonic $u_x^{+1}$). Below we denote the $\kappa$th spatial Fourier component associated with $D_x=u_x^{-\kappa}$ and its numerator polynomial by $R_\kappa(z)$ and $G_\kappa(z)$ [Fig.~\ref{fig:1}(a)].

\subsection{Magnetic flux and EP response}\label{sec:spectral-cond}

For the general closed lattice ring in Eq.~\eqref{eq:Hsingle}, the magnetic flux $\Phi$ can drive complex energy eigenvalues to coalesce, yet leaves the numerator $G_D(z)$ of every local Green's function completely unchanged. This separation stems from the geometric difference between a closed loop and an open chain: a particle accumulates the total flux phase $\pm a\Phi$ only upon completing a full circuit around the closed lattice ring, whereas evaluating the diagonal adjugate entry $\mathrm{adj}(z-\hat H)_{xx}$ deletes row and column $x$ and cuts the ring into a loop-free $(N-1)$-site open chain. Whenever a particle traverses any open-chain bond back and forth, the reciprocal Peierls flux phases cancel automatically and the hopping amplitudes enter only in pairs through the single-bond product $\alpha_x\eta_x$ (for the gauge transformation and general proof, see Appendix~\ref{app:A}). This directly yields the two-term decomposition of the characteristic polynomial of a closed lattice ring~\cite{Chambers1965,Molinari2008},
\begin{equation}\label{eq:twoterm}
P(z,\Phi)=F(z)-c(\Phi),\qquad c(\Phi)=Ae^{ia\Phi}+Be^{-ia\Phi},
\end{equation}
where $A\equiv\prod_x\alpha_x$ and $B\equiv\prod_x\eta_x$ are the full-circuit forward and backward hopping products, and both $F(z)$ and $G_D(z)$ for any diagonal weight are strictly independent of $\Phi$ (Appendix~\ref{app:A}).

In the uniform non-Hermitian Harper lattice ring, transforming to the plane-wave representation shows that the forward-backward Bragg-scattering asymmetry of $v_x=\beta u_x+\gamma u_x^{-1}$ likewise enters the characteristic polynomial solely through energy-independent full-circuit terms across the periodic Brillouin zone~\cite{JitomirskayaMarx2012,KloppOltman2026}:
\begin{equation}\label{eq:F0}
P(z,\Phi)=F_0(z)-\beta^N-\gamma^N-c(\Phi).
\end{equation}
For fixed $(N,\mu)$, apart from the energy $z$, the polynomial $F_0(z)$ depends only on the products $w$ and $V^2$, independent of the hopping asymmetry ratio, the imaginary phase shift of the potential, and the magnetic flux, and is therefore uniquely determined by the Hermitian Harper lattice rings with real $w,V^2>0$ (Appendix~\ref{app:D1}).

Equation~\eqref{eq:F0} provides a direct geometric picture of level coalescence: eigenvalues correspond to intersections between the oscillatory polynomial curve $F_0(z)$ and the horizontal constant line $\beta^N+\gamma^N+c(\Phi)$, so any EP energy where levels coalesce must be a stationary point of $F_0(z)$ [$F_0'(z)=0$]. When $N$ is odd and $w,V>0$, all $N-1$ internal Bragg gaps of the corresponding Hermitian Harper ring are strictly open, and $F_0(z)$ attains alternating nondegenerate local extrema $z_*$ [the $N-1$ distinct simple real roots of $F_0'(z)$] inside successive gaps~\cite{LuYou2024,Papanicolaou2021,Teschl2000,AvilaJitomirskaya2009}. Tuning non-Hermitian parameters or the magnetic flux until this horizontal line becomes tangent to an extremum $z_*$ inside a chosen gap, so that $c(\Phi)=F_0(z_*)-\beta^N-\gamma^N$, merges the pair of levels flanking that gap into a double root at $z_*$. Appendix~\ref{app:B} further proves that on an odd-site Harper lattice ring, as long as at least one hopping amplitude and at least one on-site potential component are nonzero, every multiple eigenvalue has geometric multiplicity one for arbitrary complex parameters; every double root therefore necessarily forms a genuine second-order EP (see Appendix~\ref{app:A} for general inhomogeneous rings).

At any second-order EP $z_*$, biorthogonal normalization of the Jordan chain (Appendix~\ref{app:A}) links the double-pole coefficient simultaneously to three physical quantities:
\begin{equation}\label{eq:C2}
C_{-2}=\frac{2\,G_D(z_*)}{F''(z_*)}=\bra{L}D\ket{R}=\frac{1}{4}\left.\partial_\epsilon\Delta E^2\right|_{\epsilon=0},
\end{equation}
where $\bra{L}$ and $\ket{R}$ are the left and right eigenstates at the EP~\cite{Hashemi2022,LuMa2026}, and $\Delta E$ is the difference between the two split eigenvalues under a weak perturbation $\hat H+\epsilon D$ sharing the same spatial profile~\cite{BidSchomerus2025}. Consequently, any spatial weight $D$ that eliminates the frequency-domain double pole simultaneously identifies a perturbation profile along which square-root level splitting is suppressed.

\subsection{Forward and backward momentum-space paths}\label{sec:duality-twopaths}

To evaluate $G_\kappa(z_*)$ directly without solving for generalized eigenstates, we transform to the Bloch plane-wave representation. Under real-space periodic boundary conditions, when we order the $N$ discrete momentum states in the periodic Brillouin zone by the single-step Bragg momentum transfer $2\pi b/N$ as $\ket{\nu}=N^{-1/2}\sum_x\omega^{b\nu x}\ket{x}$ ($\nu\in\mathbb Z_N$), the real-space lattice shift and the periodic phase operator $u=\sum_x u_x\ket{x}\bra{x}$ form a finite-dimensional Fourier-dual operator pair~\cite{Schwinger1960}. In this basis, the real-space hopping terms are diagonal and define the free dispersion energy of each plane-wave state,
\begin{equation}\label{eq:enu}
\begin{aligned}
e_\nu&=\alpha e^{ia\Phi/N}e^{i2\pi\mu\nu/N}+\eta e^{-ia\Phi/N}e^{-i2\pi\mu\nu/N}\\
&=2\sqrt{w}\cos\Bigl(\phi+\frac{2\pi\mu\nu}{N}\Bigr)\equiv e_\nu(\phi),
\end{aligned}
\end{equation}
where the effective complex phase $\phi$ is defined via $\sqrt{w}e^{i\phi}=\alpha e^{ia\Phi/N}$ (for $\eta=0$, the first line applies directly). Meanwhile, the periodic on-site potential $v_x=\beta u_x+\gamma u_x^{-1}$ induces nearest-neighbor forward Bragg scattering ($\ket{\nu}\to\ket{\nu+1}$ with amplitude $\beta$) and backward Bragg scattering ($\ket{\nu}\to\ket{\nu-1}$ with amplitude $\gamma$), so that the $N$ discrete momentum states form a closed coupled chain across the periodic Brillouin zone [depicted as a closed circle in Fig.~\ref{fig:1}(b)]. Because the weight operator $u^{-\kappa}$ shifts each momentum state backward by $\kappa$ steps ($\ket{\nu+\kappa}\to\ket{\nu}$), taking the trace $\mathrm{tr}[u^{-\kappa}(z-\hat H)^{-1}]$ directly picks out the off-diagonal Green's-function matrix elements $\bra{\nu+\kappa}(z-\hat H)^{-1}\ket{\nu}$ corresponding to a forward hop of $\kappa$ steps in momentum space, summed over all initial states $\nu$ [Fig.~\ref{fig:1}(b)].

Across the $N$ discrete momentum states, only two simple (self-avoiding) Bragg-scattering paths connect $\ket{\nu}$ to $\ket{\nu+\kappa}$: scattering $\kappa$ consecutive steps forward (amplitude product $\beta^\kappa$), or scattering $N-\kappa$ consecutive steps backward (amplitude product $\gamma^{N-\kappa}$). By the directed-graph path-expansion theorem for matrix inverses~\cite{Maybee1989}, each simple path contributes to the off-diagonal adjugate element its scattering-amplitude product multiplied by the open-chain tridiagonal principal minor of the complementary unvisited momentum states. Summing over all initial states $\nu$ yields, for every spatial Fourier order $1\le\kappa\le N-1$ (Appendix~\ref{app:B}),
\begin{equation}\label{eq:Gkappa}
G_\kappa(z)=\beta^\kappa A_{N-\kappa-1}(z)+\gamma^{N-\kappa}A_{\kappa-1}(z),
\end{equation}
where $A_m(z)$ is the sum of all open-chain principal minors spanning $m$ consecutive momentum states [$A_0(z)=N$]. For the lowest-order forward and backward weights ($\kappa=N-1$ and $\kappa=1$), the operators $u^{\pm 1}$ coincide with partial derivatives of $\hat H$ with respect to $\beta$ and $\gamma$, so summing the corner cofactors~\cite{Molinari1998} directly gives $G_{N-1}=-\partial_\beta P$ and $G_1=-\partial_\gamma P$; for intermediate orders $2\le\kappa\le N-2$, however, $u^{-\kappa}$ is not a derivative of $\hat H$ with respect to any model parameter, and $G_\kappa(z)$ must be obtained from Eq.~\eqref{eq:Gkappa} (for algebraic inversion of periodic tridiagonal matrices, see also Refs.~\cite{HopkinsKilic2018,ElShehawey2008}).

Substituting Eq.~\eqref{eq:Gkappa} into Eq.~\eqref{eq:C2} decomposes the double-pole coefficient into forward and backward Bragg-scattering contributions:
\begin{equation}\label{eq:C2kappa}
C_{-2}=\frac{2}{F_0''(z_*)}\Bigl[\beta^\kappa A_{N-\kappa-1}(z_*)+\gamma^{N-\kappa}A_{\kappa-1}(z_*)\Bigr].
\end{equation}
Equation~\eqref{eq:C2kappa} reveals two distinct mechanisms for eliminating a double pole: under unidirectional Bragg scattering ($\gamma=0,\ \beta\ne 0$), the backward path vanishes and $C_{-2}=0$ requires $A_{N-\kappa-1}(z_*)=0$; when forward and backward Bragg scattering coexist ($\beta,\gamma\ne 0$), two nonzero path contributions can interfere out of phase to yield $C_{-2}=0$.

In addition, the open-chain principal-minor sums $A_m(z)$ in Eqs.~\eqref{eq:Gkappa} and~\eqref{eq:C2kappa} are strictly independent of the effective complex phase $\phi$: summing over all $N$ initial momentum states enforces momentum-translation invariance, and every open-chain minor of length $m\le N-1$ has a total degree in the real-space hopping terms too small to wind once around the periodic Brillouin zone; together, these two properties ensure that all $\phi$-dependent phase factors cancel identically (Appendix~\ref{app:B}).

\section{Pole-order and splitting hierarchy}\label{sec:onepath}

Turning off the backward potential component ($\gamma=0,\ \beta\ne 0$) reduces the periodic on-site potential to a single complex exponential $v_x=\beta u_x$, which drives purely unidirectional Bragg scattering in momentum space and removes the backward scattering path from Eq.~\eqref{eq:C2kappa}.

\subsection{Simultaneous multi-EP coalescence}\label{sec:onepath-threshold}

Unlike a Hermitian periodic potential, where forward and backward Bragg scattering couple momentum states back and forth to open band gaps, unidirectional Bragg scattering shifts quasimomentum exclusively forward ($\ket{\nu}\to\ket{\nu+1}$), so no sequence of fewer than $N$ scattering steps can return to its initial state. Apart from the $N$-step circuit around the periodic Brillouin zone, which contributes the energy-independent constant $-\beta^N$, the energy dependence of the characteristic polynomial remains identical to that of a potential-free lattice ring:
\begin{equation}\label{eq:Fback}
P(z,\Phi)=\mathcal D_N(z;\alpha\eta)-\beta^N-c(\Phi),
\end{equation}
where $\mathcal D_N(z;w)=2w^{N/2}T_N\!\bigl(z/(2\sqrt{w})\bigr)$ is the Dickson polynomial defined via the Chebyshev polynomial of the first kind $T_N$, and $c(\Phi)$ is defined in Eq.~\eqref{eq:twoterm}. This spectral polynomial was previously obtained in Ref.~\cite{MatveenkoOuvry2014} for a nearest-neighbor ($a=b=1$) dual model with unidirectional hopping and a real cosine potential, and in Eq.~(8) of Ref.~\cite{Longhi2019PRB} for symmetric hopping at zero magnetic flux. Below, when analyzing real-flux coalescence thresholds and perturbative level splittings, we take real parameters $0<\beta<\alpha$ and $\eta\ge 0$.

Because $T_N\!\bigl(z/(2\sqrt{w})\bigr)$ alternates between $\pm 1$ at the interior extrema $z_r$ ($r=1,\dots,N-1$, ordered from highest to lowest energy), for odd $N=2M+1$, fixing the flux phase at half a flux quantum $a\Phi_0=\pi$ and increasing $\eta$ from zero causes the level pairs across all $M$ odd energy gaps ($r=1,3,\dots,N-2$) to coalesce simultaneously into second-order EPs at a common threshold:
\begin{equation}\label{eq:etaEP}
z_r=2\sqrt{w}\cos\!\left(\frac{\pi r}{N}\right),\qquad \eta_-=\bigl(\alpha^{N/2}-\beta^{N/2}\bigr)^{2/N}.
\end{equation}
This simultaneous coalescence threshold is identical for all hopping step sizes $a$ and potential period parameters $b$ coprime to $N$. Under a real magnetic flux, two additional simultaneous-coalescence branches occur: at symmetric hopping $\eta=\alpha$ [paired with a real flux satisfying $c(\Phi)=2\alpha^N-\beta^N$], where level pairs across all even gaps coalesce simultaneously, and at $\eta_+=\bigl(\alpha^{N/2}+\beta^{N/2}\bigr)^{2/N}$ with $a\Phi_0=\pi$, where level pairs across all odd gaps coalesce once again (Appendix~\ref{app:C}; see Refs.~\cite{Longhi2010PRA,Erdogan2026,Li2026NatPhys} for simultaneous multi-EP coalescence in continuous unidirectional complex crystals, reflection-symmetric open chains, and unidirectionally coupled double lattices). The $N$th-order EP response when backward hopping also vanishes ($w=0$) is discussed in Sec.~\ref{sec:summary}.

\subsection{Green's-function pole-order criterion}\label{sec:onepath-select}

At $\gamma=0$, the contiguous block of momentum states left unvisited by the forward scattering path experiences only unidirectional coupling; its open-chain submatrix is triangular, so its determinant reduces to the product of energy detunings across those unvisited states. Equation~\eqref{eq:Gkappa} accordingly simplifies to
\begin{equation}\label{eq:Gfourier}
G_\kappa(z)=\beta^\kappa\sum_{\nu_0\in\mathbb Z_N}\prod_{\nu\notin\{\nu_0,\dots,\nu_0+\kappa\}}\bigl(z-e_\nu(\phi)\bigr),
\end{equation}
where each term represents the $\kappa$-step forward path covering the $(\kappa+1)$-state interval $\{\nu_0,\dots,\nu_0+\kappa\}$, multiplied by the detunings $(z-e_\nu)$ of all remaining states outside that interval.

Because $G_\kappa(z)$ is independent of $\phi$ (Appendix~\ref{app:B}), we may evaluate $G_\kappa(z_r)$ at the convenient reference phase $\phi_r=\pi r/N$. At this reference phase, the two momentum states of equal energy $z_r$ in the free dispersion sit at $\ket{0}$ and $\ket{-j}$, where $1\le j\le N-1$ is uniquely determined by $\mu j\equiv r\pmod N$. Across the periodic Brillouin zone, hopping forward from $\ket{-j}$ to $\ket{0}$ and from $\ket{0}$ to $\ket{-j}$ requires $j$ and $N-j$ steps, respectively; these two states thus divide the zone into a short arc of length $n_r=\min(j,N-j)$ and a long arc of length $N-n_r$ [lower part of Fig.~\ref{fig:1}(b)]. We refer to $n_r$ as the momentum-space hopping length between the two equal-energy momentum states. Whenever $\kappa<n_r$, no interval of $\kappa+1$ consecutive momentum states can enclose both states simultaneously, so every term in Eq.~\eqref{eq:Gfourier} contains a vanishing detuning factor and $G_\kappa(z_r)=0$. Conversely, whenever $\kappa\ge n_r$, intervals covering the short arc (and, for $\kappa\ge N-n_r$, the long arc) enclose both states simultaneously and leave purely nonzero detuning products.

Using a positive-coefficient three-term recurrence and primitive-root-of-unity substitution, Appendix~\ref{app:C} proves that on any odd-site ring with $a$ and $b$ coprime to $N$, the sum of these nonzero contributions never vanishes (for extra cancellations at zero energy on even-site rings, see Appendix~\ref{app:C}). For $\kappa<n_r$, moreover, $z_r$ is only a simple root of $G_\kappa(z)$ [$G_\kappa'(z_r)\ne 0$]; this simple zero of the numerator cancels just one power of the double zero in the denominator and leaves a first-order pole with nonzero residue. Combined with unit geometric multiplicity for $w,\beta\ne 0$ (including arbitrary nonzero complex potential amplitude $\beta$), the double-pole coefficient $C_{-2,r}(\kappa)$ of $R_\kappa(z)$ at $z_r$ obeys the exact pole-order criterion
\begin{equation}\label{eq:select}
C_{-2,r}(\kappa)\ne 0\iff \kappa\ge n_r,\qquad n_r=\min(j,N-j).
\end{equation}

\begin{figure}[t]\centering
\includegraphics[width=8.6cm]{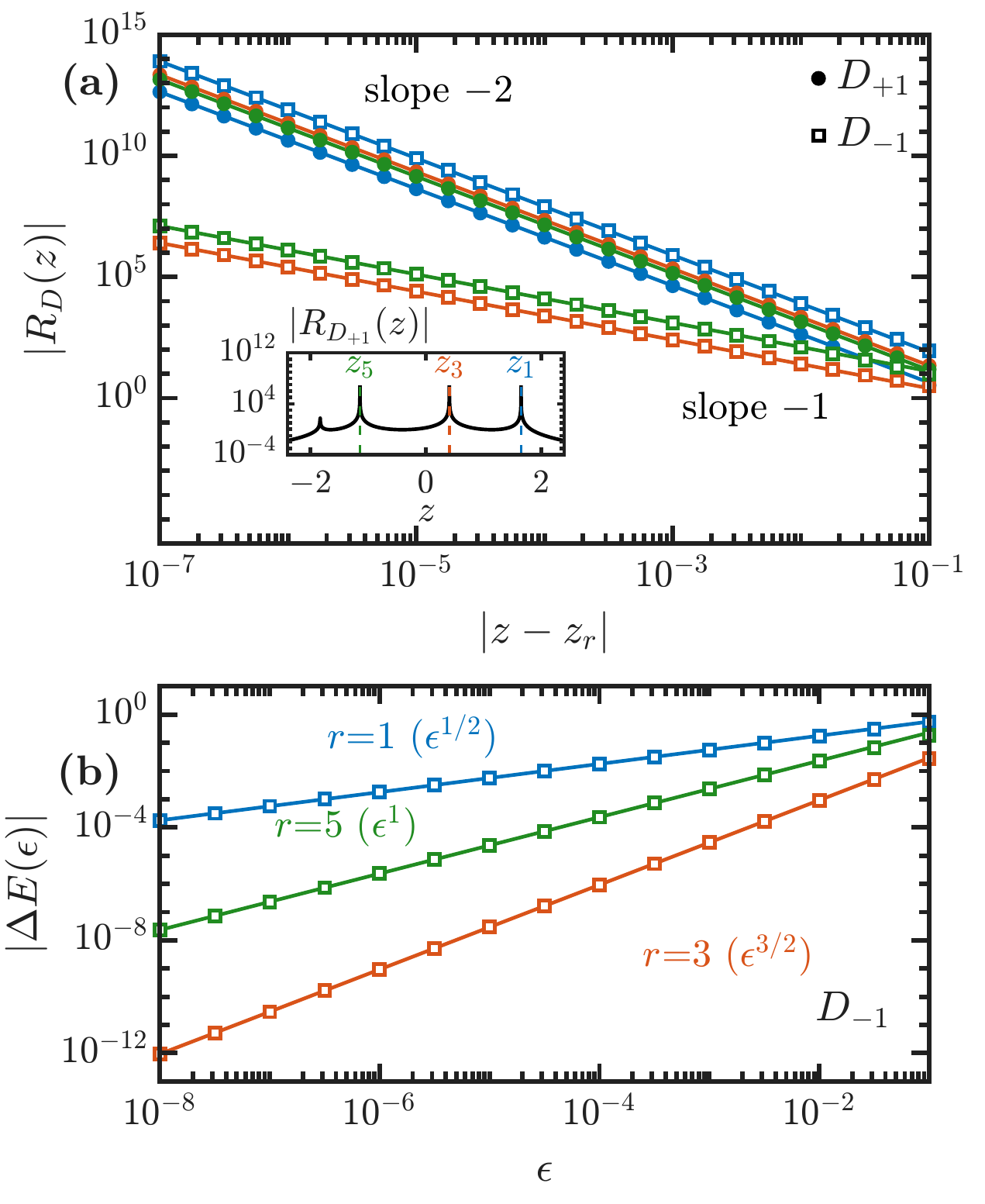}
\caption{Green's-function pole-order contrast and perturbative level splitting at the first coalescence threshold under unidirectional Bragg scattering ($\gamma=0$), where the momentum-space hopping length $n_r$ governs both double-pole retention [Eq.~\eqref{eq:select}] and backward-perturbation splitting exponents [Eq.~\eqref{eq:split}]. (a) Double-logarithmic response $\lvert R_D(z)\rvert$ near all three second-order EPs ($z>z_r$) for forward and backward spatial weights $D_{+1}=u^{-6}$ (filled circles, $\kappa=6$) and $D_{-1}=u^{-1}$ (open squares, $\kappa=1$): $D_{+1}$ retains double poles of slope $-2$ at all three EPs, whereas $D_{-1}$ retains slope $-2$ only at $r=1$ ($n_1=1$) and reduces to first-order poles of slope $-1$ at $r=3,5$ ($n_r>\kappa$); solid lines: analytical asymptotes; symbols: direct matrix inversion. Inset: real-axis full-spectrum response of $D_{+1}$, marking $z_r$ (colored dashed lines) and the nondegenerate first-order pole near $-1.83$. (b) Double-logarithmic splitting $\lvert\Delta E(\epsilon)\rvert$ under $\epsilon u_x^{-1}$ ($\kappa=1$, same colors), showing slopes $1/2$ ($r=1$), $1$ ($r=5$), and $3/2$ ($r=3$); solid lines: analytical power laws; symbols: high-precision direct diagonalization. Parameters: $N=7,\ a=b=1,\ \alpha=1,\ \beta=0.8,\ \gamma=0,\ \eta=\eta_-,\ a\Phi_0=\pi$ ($r=1,3,5$ give $n_r=1,3,2$).}\label{fig:2}
\end{figure}

Along any real-flux simultaneous-coalescence branch, as the gap index $r$ runs over all odd (or all even) gaps, the momentum-space hopping length $n_r$ takes each integer from $1$ to $M$ once, so $R_\kappa(z)$ retains double poles at precisely $\min(\kappa,M)$ EPs. Figure~\ref{fig:2}(a) illustrates this contrast on a seven-site nearest-neighbor ring with fundamental potential period ($N=7,\ a=b=1$, where the odd gaps $r=1,5,3$ have $n_1=1,\ n_5=2,\ n_3=3$): superposing the same set of site-resolved local Green's functions with forward and backward spatial phases matching the potential period, $D_{+1}\equiv u^{+1}=u^{-6}$ ($\kappa=6$) and $D_{-1}\equiv u^{-1}$ ($\kappa=1$), yields double poles of double-logarithmic slope $-2$ at all three EPs for $D_{+1}$, whereas $D_{-1}$ retains a double pole only at $r=1$ ($n_1=1$) and reduces to first-order poles of slope $-1$ at $r=5$ and $r=3$, whose hopping lengths are two and three steps, respectively.

\subsection{Higher-order perturbative level splitting}\label{sec:onepath-splitting}

By Eqs.~\eqref{eq:C2} and~\eqref{eq:select}, any EP whose double pole vanishes under the weight $u_x^{-\kappa}$ ($\kappa<n_r$) also ceases to exhibit square-root level splitting under a weak perturbation $\epsilon u_x^{-\kappa}$ of the same spatial profile. Because adding an on-site perturbation $\epsilon u_x^{-\kappa}$ leaves both the real-space hoppings and the flux term $c(\Phi)$ unaltered, the energy-dependent part of the perturbed characteristic polynomial remains independent of $\phi$, allowing the eigenvalue splitting to be analyzed at the same reference phase $\phi_r=\pi r/N$. Compared with generic non-Hermitian matrix perturbations around EPs~\cite{SeyranianKirillovMailybaev2005,MaEdelman1998,Grom2025,WangYan2025,Mandal2026}, the unidirectional commensurate lattice ring at $\phi_r$ obeys two built-in structural constraints: first, a transpose reflection symmetry swapping the two equal-energy momentum states and reversing the scattering direction ensures identical diagonal self-energy corrections for the two states, canceling the difference between their effective diagonal terms; second, restoring the full-ring flux-term difference between $\Phi_0$ and the reference phase $\phi_r$ via the coalescence threshold condition $c(\Phi_0)=2(-1)^r w^{N/2}-\beta^N$ cancels the unperturbed full-zone forward-scattering circuit $-\beta^N$ (for the explicit matrix form and derivation, see Appendix~\ref{app:D2}).

Under these two constraints, recoupling the two equal-energy momentum states separated by momentum-space hopping length $n_r$ across the periodic Brillouin zone requires forward Bragg scattering to be closed by at least $q=\lceil n_r/\kappa\rceil$ backward jumps of $-\kappa$ steps supplied by $\epsilon u_x^{-\kappa}$. After canceling the unperturbed full-zone circuit $-\beta^N$, the net forward-backward coupling contribution entering $\Delta E^2$ scales as $\epsilon^q$, yielding higher-order power-law level splitting:
\begin{equation}\label{eq:split}
\begin{aligned}
\Delta E^2&=4\mathcal W_0\epsilon^q\bigl[1+O(\epsilon)\bigr]\qquad\bigl(q=\lceil n_r/\kappa\rceil\bigr),\\
\Delta E^2\big|_{\kappa=1}&=\frac{4(\beta\epsilon)^{n_r}}{(\Pi_r^{\rm int})^2}\bigl[1+O(\epsilon)\bigr].
\end{aligned}
\end{equation}
Here $\mathcal W_0$ sums the contributions of all scattering paths coupling the two equal-energy momentum states with the minimum number $q$ of backward perturbation jumps (including both the short and long arcs whenever both reach the lowest order $q$), and $\Pi_r^{\rm int}$ denotes the product of nonzero detunings $z_r-e_\nu(\phi_r)$ over all intermediate momentum states along the short arc at $z_r$ (set to $1$ for $n_r=1$). The first line of Eq.~\eqref{eq:split} holds whenever $\mathcal W_0\ne 0$. Appendices~\ref{app:C} and~\ref{app:D2} prove that $\mathcal W_0\ne 0$ holds unconditionally whenever $q=1$ (where a single perturbation jump spans $n_r$ and recovers square-root splitting~\cite{BidSchomerus2025}), whenever $n_r$ is an integer multiple of $\kappa$, or whenever $\gcd(r,N)=1$; these three cases already encompass the same-period backward perturbation $\kappa=1$ and every gap of any odd-prime-site ring. For $q\ge 3$, $\Delta E\propto\epsilon^{q/2}$ decays superlinearly at small $\epsilon$, strongly blunting the EP against the perturbation. In Fig.~\ref{fig:2}(b), applying the same-period backward perturbation $\epsilon u_x^{-1}$ to the seven-site ring splits the three simultaneously coalesced second-order EPs with distinct power laws $\epsilon^{1/2}$, $\epsilon^1$, and $\epsilon^{3/2}$.

Unidirectional Bragg scattering in the periodic Brillouin zone thus locks both the minimum spatial Fourier order $\kappa$ retaining a double pole and twice the splitting exponent under a same-period backward perturbation to the same momentum-space hopping length $n_r$. Microscopically, in a Hermitian crystal under a weak periodic potential ($V\ll\sqrt{w}$), coupling a pair of momentum states of equal energy separated by momentum-space hopping length $n_r$ requires $n_r$th-order virtual scattering through intermediate momentum states to open the $r$th gap at order $V^{n_r}$; $n_r$ accordingly coincides with the minimal-magnitude integer solution of the Diophantine gap-labeling equation, Eq.~(9) of Ref.~\cite{TKNN1982} [whose $(p,q)$ correspond to $(N,\mu)$ here]. As a continuum counterpart, one-dimensional parity-time-symmetric optical lattices perturbed at their fundamental period near the unidirectional threshold likewise exhibit Bragg-gap openings and odd-gap complex bifurcations scaling with exponents equal to half the corresponding Bragg order~\cite{Nixon2012}.

\section{Path cancellation and splitting crossovers}\label{sec:twopaths}

Restoring the backward component of the on-site potential ($\gamma\ne 0$) simultaneously activates both forward and backward Bragg-scattering paths across the periodic Brillouin zone.

\begin{figure*}[t]\centering
\includegraphics[width=16.4cm]{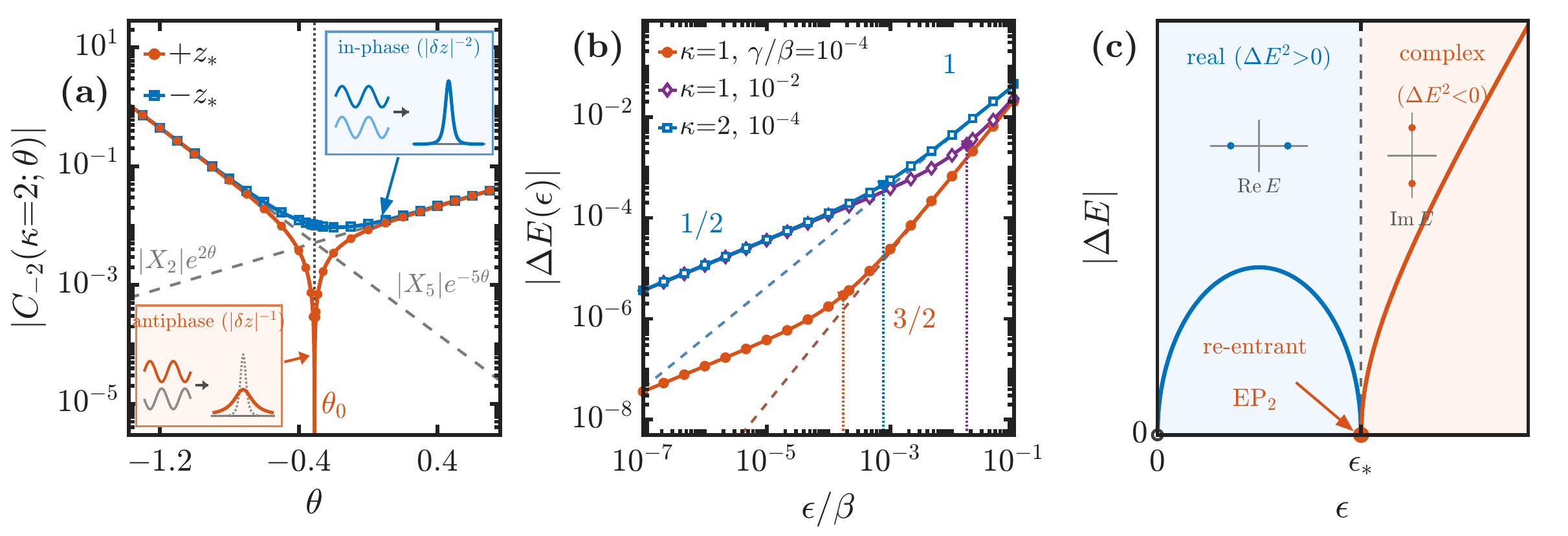}
\caption{Interference between forward and backward Bragg scattering, level-splitting scaling crossovers, and re-entrant second-order EPs in complex-phase nonreciprocal Harper rings. (a) Semilogarithmic $\lvert C_{-2}(\kappa=2;\theta)\rvert$ versus $\theta$ for two independent fixed-spectrum lattice-ring families locking the EP via Eq.~\eqref{eq:Tdef} at $+z_*$ (orange) and the paired negative gap $-z_*$ (blue), with inset detuning $\delta z=z\mp z_*$: in the $+z_*$ family, opposite-sign paths cancel out of phase at $\theta_0$ (vertical dotted line), collapsing the double-pole peak into a first-order peak (lower-left inset, $\lvert\delta z\rvert^{-1}$; gray dotted curve: uncanceled double pole); in the $-z_*$ family, same-sign paths add in phase and preserve the double-pole peak (upper-right inset, $\lvert\delta z\rvert^{-2}$). Solid curves: Eq.~\eqref{eq:Cfamily}; gray dashed lines: single-path magnitudes; symbols: complex-frequency contour integration on the original rings. (b) Splitting crossover under $\epsilon u_x^{-\kappa}$ at $a\Phi=\pi,\ \eta=\eta_3(\gamma)$ for gap $r=3$ ($n_3=3$): two $\kappa=1$ datasets [$\gamma/\beta=10^{-4},10^{-2}$; solid curves: Eq.~\eqref{eq:crossover_k1}] cross $\epsilon_c=\sqrt{3}\gamma$ (vertical dotted lines) from slope $1/2$ toward $3/2$, while $\kappa=2$ [solid curve: Eq.~\eqref{eq:crossover_gen}] crosses the asymptote intersection $\epsilon_c\approx 7.66\gamma$ from slope $1/2$ to $1$; tilted dashed lines: $\gamma=0$ power laws; symbols: high-precision direct diagonalization. (c) Schematic re-entrant second-order EP ($\mathrm{EP}_2$) driven by competing opposite-sign backward paths [leading-order $\Delta E^2\propto\epsilon(\epsilon_*-\epsilon)$; nine-site example in Eq.~\eqref{eq:appD-n9} of Appendix~\ref{app:D2}]: the blue arc ($0<\epsilon<\epsilon_*$, $\operatorname{Re}E$ splitting) bends back to re-coalesce into a new $\mathrm{EP}_2$ at $\epsilon_*$ (red dot) before switching to the red-orange branch ($\epsilon>\epsilon_*$, $\operatorname{Im}E$ complex-conjugate splitting). Parameters in (a,b): $N=7,\ a=b=1$; (a) $r=3,\ w=1,\ V=0.35$ ($z_*\approx 0.426,\ \theta_0\approx -0.31$); (b) $\alpha=1,\ \beta=0.8$, with $\gamma/\beta=10^{-4},10^{-2}$ for $\kappa=1$ and $\gamma/\beta=10^{-4}$ for $\kappa=2$.}\label{fig:3}
\end{figure*}

\subsection{Spectrum-preserving parameter compensation}\label{sec:iso-family}

As seen from Eq.~\eqref{eq:F0}, holding the single-bond hopping product $w=\alpha\eta>0$ and the potential-amplitude product $V^2=\beta\gamma>0$ constant fixes the non-winding polynomial $F_0(z)$ [as well as all $A_m(z)$]; varying $\beta/\gamma$ alters only the full-zone circuit term $-\beta^N-\gamma^N$, a constant offset that can be compensated exactly by the real-space closed-loop term $c(\Phi)$. Explicitly, selecting the stationary energy $z_*$ [$F_0'(z_*)=0$] inside any chosen gap of an odd-site ring, parameterizing the potential amplitudes as $\beta=Ve^{\theta}$ and $\gamma=Ve^{-\theta}$ via a real parameter $\theta$ (the imaginary phase shift of the on-site potential), and enforcing
\begin{equation}\label{eq:Tdef}
c(\Phi)=T(\theta)\equiv F_0(z_*)-2V^N\cosh N\theta,
\end{equation}
constructs a continuous family of lattice rings sharing an identical characteristic polynomial $F_0(z)-F_0(z_*)$: Eq.~\eqref{eq:Tdef} locks $z_*$ as a second-order EP of unit geometric multiplicity (Appendix~\ref{app:B}) while keeping every other complex energy eigenvalue invariant as $\theta$ varies continuously.

Within the physical parameter space of positive hopping amplitudes ($\alpha,\eta>0$) and real magnetic flux, Eq.~\eqref{eq:Tdef} is realized continuously by piecewise tuning either the real magnetic flux or the forward-to-backward hopping ratio: for $\lvert T(\theta)\rvert\le 2w^{N/2}$, one keeps symmetric hopping $\alpha=\eta=\sqrt{w}$ and tunes the real magnetic flux continuously via $\cos a\Phi=T(\theta)/(2w^{N/2})$; for $\lvert T(\theta)\rvert>2w^{N/2}$, one pins the flux phase at the boundary value $a\Phi\equiv 0$ ($T>0$) or $a\Phi\equiv\pi$ ($T<0$) $\pmod{2\pi}$ and tunes the forward-to-backward hopping ratio according to $(\alpha/\eta)^{N/2}+(\eta/\alpha)^{N/2}=\lvert T(\theta)\rvert/w^{N/2}$. This coordinated compensation among real-space nonreciprocal hopping, magnetic flux, and the potential's imaginary phase shift parallels spectrum-preserving mappings under Aubry duality in non-Hermitian quasiperiodic lattices~\cite{Jiang2019,Longhi2019,LiuZhouChen2021}.

\subsection{Out-of-phase double-pole cancellation}\label{sec:antiphase-zero}

Along this family of lattice rings, varying $\theta$ scales the weights of the forward and backward Bragg-scattering paths oppositely as $e^{\kappa\theta}$ and $e^{-(N-\kappa)\theta}$. Substituting $\beta=Ve^{\theta}$ and $\gamma=Ve^{-\theta}$ into Eq.~\eqref{eq:C2kappa} expresses the double-pole coefficient of the $\kappa$th spatial Fourier component at the EP $z_*$ as
\begin{equation}\label{eq:Cfamily}
\begin{aligned}
C_{-2}(\kappa;\theta)&=X_\kappa e^{\kappa\theta}+X_{N-\kappa}e^{-(N-\kappa)\theta},\\
X_m&\equiv\frac{2V^m A_{N-m-1}(z_*)}{F_0''(z_*)},\\
e^{N\theta_0}&=-\frac{X_{N-\kappa}}{X_\kappa}\qquad(X_\kappa X_{N-\kappa}<0).
\end{aligned}
\end{equation}
Superposing the forward and backward Bragg-scattering waves at detection produces two contrasting frequency-domain responses [insets of Fig.~\ref{fig:3}(a)]. When the two path amplitudes have opposite signs ($X_\kappa X_{N-\kappa}<0$), tuning $\theta$ to the unique balance point $\theta_0$ brings the forward and backward scattering waves into exact out-of-phase cancellation: the sharp second-order super-Lorentzian peak collapses in place, and the pole order is reduced to at most first order, leaving an ordinary first-order Lorentzian peak whenever the first-order residue is nonzero [lower-left inset of Fig.~\ref{fig:3}(a)], while square-root level splitting along the same spatial profile vanishes as well. Conversely, when the two path amplitudes share the same sign ($X_\kappa X_{N-\kappa}>0$), the two scattering waves add in phase across the entire parameter family, so the second-order super-Lorentzian peak persists throughout and cannot be switched off via Eq.~\eqref{eq:Tdef} [upper-right inset of Fig.~\ref{fig:3}(a)].

On an odd-site lattice ring, positive-negative spectral symmetry guarantees that such out-of-phase cancellation always occurs in paired energy gaps. Shifting the effective phase by $\phi\to\phi+\pi$ reverses the sign of the entire free dispersion, so stationary points of $F_0(z)$ always appear in symmetric positive and negative gap pairs $+z_*$ and $-z_*$. Locking the EP at $+z_*$ and at $-z_*$ via Eq.~\eqref{eq:Tdef} yields two independent families of lattice rings with fixed characteristic polynomials $F_0(z)-F_0(z_*)$ and $F_0(z)+F_0(z_*)$, respectively, each preserving all complex energy eigenvalues. Because the forward path ($\kappa$ steps) and backward path ($N-\kappa$ steps) connecting the same initial and final momentum states have step counts summing to the odd integer $N$, one path always has an odd step count while the other has an even step count. Under energy sign reversal between symmetric positive and negative gaps $+z_*$ and $-z_*$, the odd-step and even-step paths acquire an exact relative minus sign, reversing the sign of $X_\kappa X_{N-\kappa}$ (Appendix~\ref{app:D1}). Consequently, for any spatial Fourier order $1\le\kappa\le N-1$ with $X_\kappa,X_{N-\kappa}\ne 0$, the two independent ring families locked at $+z_*$ and $-z_*$ are necessarily paired: one undergoes out-of-phase cancellation while the other exhibits in-phase reinforcement [Fig.~\ref{fig:3}(a)].

\subsection{Splitting crossovers and re-entrant EPs}\label{sec:crossover}

We finally examine the continuous crossover as a weak backward potential component is turned on from the unidirectional limit ($\gamma\to 0^+$). Holding the real positive parameters $0<\beta<\alpha$, the site number $N$, the Fourier order $\kappa$, a chosen odd gap $r$, and half a flux quantum $a\Phi=\pi$ fixed, we first adjust the backward-hopping threshold $\eta=\eta_r(\gamma)$ smoothly with $\gamma$ so that the gap-$r$ eigenvalue pair remains coalesced; the threshold shifts only at higher order, $\eta_r(\gamma)-\eta_-=O(\gamma^{n_r})$. Whereas components with $\kappa\ge n_r$ approach their nonzero unidirectional limits smoothly, for any component with $\kappa<n_r$, combining the $n_r$ forward steps spanning the two equal-energy momentum states along the short arc with $n_r-\kappa$ weak backward Bragg-scattering steps supplies a net $+\kappa$ momentum shift and thereby restores a nonzero double-pole coefficient proportional to $\beta^{n_r}\gamma^{n_r-\kappa}$. Evaluating the leading coefficient at the unidirectional threshold $w_-=\alpha\eta_-$ gives
\begin{equation}\label{eq:endpoint}
\begin{aligned}
C_{-2,r}(\kappa)&=\beta^{n_r}\gamma^{n_r-\kappa}K_r(\kappa)\,\bigl[1+O(\gamma)\bigr],\\
K_r(\kappa)&\equiv\frac{P_{\rm S}(\kappa-1)}{(\Pi^{\rm int}_r)^2}\ne 0.
\end{aligned}
\end{equation}
Here $P_{\rm S}(\kappa-1)$ is the sum of energy-detuning products over all subintervals of $\kappa-1$ consecutive interior momentum states along the short arc at the reference phase $\phi_r$; for $\kappa=1$, the empty product equals $1$, so summing over the $n_r$ single-step positions along the short arc yields $P_{\rm S}(0)=n_r$. Appendix~\ref{app:D2} proves that $K_r(\kappa)\ne 0$ for all $a$ and $b$ coprime to $N$.

Next, for a given $\gamma>0$, we fix $\eta=\eta_r(\gamma)$ and sweep a weak backward periodic perturbation $\epsilon u_x^{-\kappa}$ ($1\le\kappa<n_r$). The eigenvalue splitting is governed by competition between backward potential scattering and multi-step jumps from the external perturbation: at ultraweak $\epsilon$, backward potential steps $\gamma$ assist a single perturbation jump to close the momentum-space loop and restore square-root splitting~\cite{BidSchomerus2025}; at larger $\epsilon$, repeated perturbation jumps dominate and recover the higher-order power law of Eq.~\eqref{eq:split} (Appendix~\ref{app:D2}).

The most transparent case is the same-period backward perturbation ($\kappa=1$): in momentum space, adding $\epsilon u_x^{-1}$ simply shifts the backward Bragg-scattering amplitude from $\gamma$ to $\gamma+\epsilon$, yielding a parameter-free closed-form expression across the entire positive crossover regime ($\gamma,\epsilon>0$):
\begin{equation}\label{eq:crossover_k1}
\begin{aligned}
\Delta E(\epsilon;\gamma)&=\frac{2\beta^{n_r/2}}{\lvert\Pi^{\rm int}_r\rvert}\sqrt{(\gamma+\epsilon)^{n_r}-\gamma^{n_r}}\,\bigl[1+O(\gamma+\epsilon)\bigr],\\
\epsilon_c(\gamma)&=n_r^{1/(n_r-1)}\gamma\qquad(n_r>1).
\end{aligned}
\end{equation}
The level splitting scales as $\epsilon^{1/2}$ for $\epsilon\ll\epsilon_c(\gamma)$ and crosses over to $\epsilon^{n_r/2}$ for $\epsilon\gg\epsilon_c(\gamma)$, with the crossover scale $\epsilon_c(\gamma)$ shifting linearly with $\gamma$ [Fig.~\ref{fig:3}(b)].

For higher-order spatial Fourier perturbations ($2\le\kappa<n_r$), coupling the two equal-energy momentum states combines pure $-\kappa$-step perturbation paths with mixed paths assisted by single-step backward potential scattering, giving the leading asymptotic expansion
\begin{equation}\label{eq:crossover_gen}
\Delta E^2(\epsilon;\gamma)\simeq\sum_{m=1}^{q-1}c_m\gamma^{n_r-m\kappa}\epsilon^m+4\mathcal W_0\epsilon^q,
\end{equation}
whose explicit coefficients $c_m$ and uniform remainder bound for arbitrary $\epsilon/\gamma$ ratios are derived in Eq.~\eqref{eq:app-cross-gen} of Appendix~\ref{app:D2}. Every mixed-path coefficient $c_m$ ($1\le m\le q-1$) is unconditionally nonzero, with the $m=1$ term reproducing the square-root splitting restored by Eq.~\eqref{eq:endpoint}, whereas only the final pure-perturbation term requires $\mathcal W_0\ne 0$. When $q=2$ (so two perturbation jumps span the momentum-space hopping length $n_r$) or when $n_r$ is an integer multiple of $\kappa$, path competition concentrates at a single characteristic scale $\epsilon_c\propto\gamma^{n_r-(q-1)\kappa}$, across which the splitting passes directly from potential-assisted $\epsilon^{1/2}$ scaling to perturbation-dominated $\epsilon^{q/2}$ scaling [Fig.~\ref{fig:3}(b)]. Conversely, when $q\ge 3$ and $n_r$ is not an integer multiple of $\kappa$, mixed paths with different numbers of perturbation jumps take over sequentially and open an intermediate power-law regime of slope $(q-1)/2$ between the square-root and $\epsilon^{q/2}$ regimes (for the full classification, see Appendix~\ref{app:D2}).

More interestingly, when the weak-perturbation potential-assisted path and the higher-order perturbation path carry opposite signs, their competition produces a re-entrant second-order EP inside the crossover regime. Consider the minimal two-term competition shown in Fig.~\ref{fig:3}(c) ($q=2$, with a positive weak-perturbation term and a negative higher-order term): for $0<\epsilon<\epsilon_*$, the positive potential-assisted path dominates ($\Delta E^2>0$), so the coalesced levels first split apart along the real energy axis and then bend back toward each other as the negative higher-order term grows. At the finite critical perturbation $\epsilon=\epsilon_*$, the two competing backward contributions cancel exactly ($\Delta E^2=0$), causing the split levels to re-coalesce into a new second-order EP. Beyond $\epsilon_*$, the negative higher-order path overtakes the weak-perturbation contribution ($\Delta E^2<0$), and the two eigenvalues separate along the imaginary energy axis into a complex-conjugate pair. Reversing the overall sign of both terms inverts this sequence, switching from complex-conjugate splitting through a re-entrant EP to real level splitting. The rescaled-polynomial criterion for general multi-term competition and an explicit nine-site analytical example are provided in Appendix~\ref{app:D2}.

\section{Summary and discussion}\label{sec:summary}

In this work, we have uncovered a momentum-space mechanism governing multi-EP responses and perturbative splitting in non-Hermitian Harper lattice rings. Under unidirectional momentum-space hopping, level pairs across multiple gaps coalesce simultaneously into second-order EPs whose behavior is controlled by each gap's momentum-space hopping length: reversing the sign of the spatial phase in a periodic superposition creates a clear pole-order contrast, and under a weak periodic perturbation the splitting exponent rises stepwise from square-root to linear and higher powers so that these EPs become progressively less sensitive. Turning on bidirectional hopping allows coordinated internal-parameter tuning to eliminate a target double pole via coherent cancellation of forward and backward paths while preserving the entire complex spectrum and the EP itself. In the weak bidirectional-hopping regime under a weak periodic perturbation, competition between backward-hopping-assisted and higher-order perturbation paths drives a splitting crossover and, when these two paths carry opposite signs, induces a re-entrant second-order EP at finite perturbation strength with a switch between real and complex-conjugate splitting.

These exact results reveal two physical principles that generalize to broader periodic non-Hermitian lattices. First, there is a \emph{geometric separation between the closed-loop phase driving level coalescence and the open-chain propagation governing local Green's-function numerators}: whenever deleting any single site breaks every closed circuit carrying the coalescence-driving parameter (such as magnetic flux or a twisted boundary phase), the numerator polynomial of any weighted local Green's function depends solely on the remaining open-chain propagation and stays independent of that parameter. Higher-order pole coefficients can thus be computed analytically from this open-chain numerator polynomial without solving for generalized eigenstates, and this geometric separation enables spectrum-preserving path-interference control when multiple paths coexist. Second, \emph{the momentum-space hopping length directly sets both the pole order and the perturbative splitting exponent of same-order EPs in periodic lattices}: in discrete momentum space, each Fourier component of a periodic perturbation acts as fixed-step directed hopping. Whenever unidirectional momentum-space hopping couples two momentum states of equal energy and a symmetry---such as our model's transpose reflection symmetry---cancels lower-order diagonal self-energy differences between them, the hopping length $n_r$ connecting the two states locks the periodic spatial weighting order required to retain a double pole, the stepwise rise of weak-perturbation splitting from square-root to linear and higher powers, and the power-law recovery of suppressed double poles under weak backward hopping.

Guided by these two principles, the non-Hermitian Harper lattice ring provides a minimal analytical benchmark for multi-EP responses and path interference in periodic lattices and generalizes naturally. Within the tight-binding framework, arbitrary translation-invariant long-range nonreciprocal hopping stays diagonal in the plane-wave basis, so Eq.~\eqref{eq:Gkappa} remains exact upon substituting the free dispersion $e_\nu$, while step-$\pm a$ hopping further permits $\phi$-independent evaluation of $A_m(z)$ on the Hermitian reference ring; higher-frequency spatial potential components introduce longer-range momentum-space couplings and generalize the double-pole coefficient to a coherent sum over multiple self-avoiding paths. In the fully unidirectional limit ($\eta=\gamma=0,\ \beta\ne 0$ with $\beta^N+\alpha^N e^{ia\Phi}=0$), all $N$ eigenvalues coalesce at $z=0$ into an $N$th-order EP ($\mathrm{EP}_N$) of unit geometric multiplicity, where Appendix~\ref{app:B} gives $R_\kappa(z)=N\beta^\kappa/z^{\kappa+1}$ with pole order $\kappa+1$ stepping from $2$ to $N$. Toward broader platforms, extending momentum-space path interference to two-dimensional magnetic-Brillouin-zone networks in synthetic frequency dimensions or two-dimensional non-Hermitian Hofstadter lattices~\cite{Longhi2025} may uncover direction-dependent pole orders along higher-dimensional exceptional lines or Weyl exceptional rings~\cite{Liu2022PRL}. In realistic samples, weak on-site disorder competes with point-gap topology and opens forbidden momentum-space hopping paths to produce a weak square-root splitting background~\cite{Wanjura2021,Cheng2026Disorder}; quantifying its effect determines tolerance thresholds for higher-order power-law scaling. Moreover, in coupled microcavity rings near the lasing threshold or with saturable gain, combining spectrum-preserving path cancellation with nonlinear mode competition and noise bounds~\cite{Ji2023NatComm,Darcie2025PRA,ZhengChong2025} may offer selective lasing-mode control without shifting linear lasing frequencies.

Finally, the pole-order contrast and spectrum-preserving coherent path cancellation can be tested in coupled optical microcavity rings~\cite{Hodaei2017,WangVahala2020,Soleymani2022}, nonreciprocal active electrical circuits~\cite{Helbig2020,Zhang2024NatComm,Zhao2024NatComm}, or synthetic frequency dimensions in a single electro-optically modulated microring resonator~\cite{WangScience2021,Cheng2026SciAdv}. Experimental measurements must prevent local probe-induced splitting: coupling a single probe at rate $\gamma_{\rm p}$ to one site adds a local out-coupling loss self-energy causing parasitic splitting ($\Delta E_{\rm p}^2\simeq -2i\gamma_{\rm p}C_{-2}^{(x)}$) whenever the single-site double-pole coefficient $C_{-2}^{(x)}\ne 0$. Attaching impedance-matched ports of uniform coupling rate $\gamma_{\rm p}$ to all sites---driving one port at a time while terminating all others in matched loads---reduces the total port self-energy to a uniform imaginary frequency shift $-\frac{i}{2}\gamma_{\rm p}\hat I$ that adds only a common background linewidth without splitting any EP. At each port, the background-subtracted complex reflection spectrum $1-S_{xx}$ is proportional to the frequency-shifted local Green's function; superposing these measured spectra in post-processing with forward and backward periodic spatial phases such as $D_{\pm 1}$ reconstructs the pole-order contrast of Fig.~\ref{fig:2}(a) from one dataset. In lossy devices, resolving double-logarithmic slopes $-2$ and $-1$ requires frequency detunings exceeding the total loss linewidth yet far below adjacent level spacings, while rational-pole fitting of multi-port complex reflection spectra tracks both the real and imaginary parts of complex level splittings across perturbative crossovers.

\appendix
\section{Characteristic polynomial and double-pole coefficient}\label{app:A}

\subsection*{1. Open-chain recurrence and flux dependence}

Without inverting any hopping amplitude, we derive here the magnetic-flux dependence of the characteristic polynomial and local Green's-function numerators for the general closed lattice ring $\hat H(\Phi)$ in Eq.~\eqref{eq:Hsingle} [$N\ge 3,\ \gcd(a,N)=1$], where the bond hopping amplitudes $\alpha_x,\eta_x\in\mathbb C$ may vanish and both the on-site potential $v_x$ and magnetic flux $\Phi$ take arbitrary complex values. Reordering sites along the hopping step $a$ via $y_s\equiv sa\bmod N$ ($s\in\mathbb Z_N$) and denoting the reordered forward hoppings, backward hoppings, and on-site potentials by $\tilde\alpha_s,\tilde\eta_s,\tilde v_s$ with single-bond products $h_s\equiv\tilde\alpha_s\tilde\eta_s$, the matrix $z-\hat H(\Phi)$ becomes cyclic tridiagonal with diagonal entries $z-\tilde v_s$ and off-diagonal entries $-\tilde\alpha_s e^{ia\Phi/N}$ at $(s,s+1)$ and $-\tilde\eta_s e^{-ia\Phi/N}$ at $(s+1,s)$.

Let $L_{p,q}$ denote the determinant of the contiguous open-chain tridiagonal submatrix spanning indices $p$ through $q$ of length at most $N$ ($q-p+1\le N$, indices modulo $N$), with $L_{p,p-1}=1$ and $L_{p,q}=0$ for $q<p-1$. Laplace expansion along the last row yields
\begin{equation}
L_{p,k}=(z-\tilde v_k)L_{p,k-1}-h_{k-1}L_{p,k-2},
\label{eq:appA-rec}
\end{equation}
whose recurrence coefficients depend only on $\tilde v_k$ and $h_{k-1}$, completely free of the magnetic-flux phase. Expanding the determinant of the closed lattice ring across the closing bond $(N-1,0)$ combines all non-winding terms into a difference of open-chain determinants, while the forward and backward closed circuits winding once around the ring contribute $-Ae^{ia\Phi}$ and $-Be^{-ia\Phi}$, respectively~\cite{Chambers1965,Molinari2008}:
\begin{equation}
\begin{aligned}
P(z,\Phi)&\equiv\det[z-\hat H(\Phi)]=F(z)-c(\Phi),\\
F(z)&=L_{0,N-1}-h_{N-1}L_{1,N-2},\\
c(\Phi)&=A e^{ia\Phi}+B e^{-ia\Phi},
\end{aligned}
\label{eq:appA-sep}
\end{equation}
with $A\equiv\prod_x\alpha_x$ and $B\equiv\prod_x\eta_x$, establishing Eq.~\eqref{eq:twoterm}. Likewise, each diagonal adjugate entry $\mathrm{adj}[z-\hat H(\Phi)]_{s,s}=L_{s+1,s+N-1}$ depends solely on $\{h_k,\tilde v_k\}$, proving that the numerator polynomial $G_D(z)$ for any diagonal weight $D$ is strictly independent of both $\Phi$ and hopping-amplitude asymmetry (even when zero bonds are present). In particular, for the equal-weight sum $D=\hat I$ one obtains $G_{\hat I}(z)=\sum_s L_{s+1,s+N-1}=\partial_z P(z,\Phi)$, distinct from the zero-momentum plane-wave response $N^{-1}\sum_{x,x'}\bra{x}[z-\hat H(\Phi)]^{-1}\ket{x'}$ which additionally includes off-diagonal propagation $x\ne x'$.

\subsection*{2. Flux condition for second-order EPs}

Suppose a multiple root $z_*$ satisfies $P(z_*,\Phi_*)=P_z(z_*,\Phi_*)=0$. If its geometric multiplicity is at least $2$, then $\mathrm{rank}[z_*-\hat H(\Phi_*)]\le N-2$ and hence $\mathrm{adj}[z_*-\hat H(\Phi_*)]=0$. Substituting this into Jacobi's formula $\partial_\Phi P(z_*,\Phi_*)=\mathrm{tr}\{\mathrm{adj}[z_*-\hat H(\Phi_*)]\,\partial_\Phi[-\hat H(\Phi_*)]\}=0$ together with Eq.~\eqref{eq:appA-sep} forces $c'(\Phi_*)=ia(Ae^{ia\Phi_*}-Be^{-ia\Phi_*})=0$. For $AB\ne 0$ this requires $c(\Phi_*)=\pm 2\sqrt{AB}$; when exactly one of $A$ and $B$ vanishes, no solution exists whenever $c(\Phi_*)\ne 0$; when $A=B=0$, $c(\Phi)\equiv 0$ imposes no constraint. Consequently, whenever $c(\Phi_*)\ne\pm 2\sqrt{AB}$ (which automatically includes the one-sided zero-product case with $c(\Phi_*)\ne 0$), the multiple root $z_*$ necessarily has geometric multiplicity $1$.

\subsection*{3. Jordan-chain derivation of \texorpdfstring{Eq.~\eqref{eq:C2}}{Eq. (5)}}

Let $z_*$ be a double eigenvalue of geometric multiplicity $1$ [$P(z_*)=P'(z_*)=0,\ F''(z_*)\ne 0$]. Denote by $\Pi$ the spectral projector onto the corresponding two-dimensional generalized eigenspace and by $\mathcal N\equiv(\hat H-z_*)\Pi$ ($\mathcal N^2=0$) the associated nilpotent operator. The right and left Jordan chains satisfy $(\hat H-z_*)\ket{R}=0$, $(\hat H-z_*)\ket{R_1}=\ket{R}$, $\bra{L}(\hat H-z_*)=0$, and $\bra{L_1}(\hat H-z_*)=\bra{L}$; under biorthogonal normalization $\braket{L|R_1}=\braket{L_1|R}=1$ and $\braket{L|R}=\braket{L_1|R_1}=0$, one has $\Pi=\ket{R}\bra{L_1}+\ket{R_1}\bra{L}$ and $\mathcal N=\ket{R}\bra{L}$. The Laurent expansion $(z-\hat H)^{-1}\Pi=\Pi/(z-z_*)+\mathcal N/(z-z_*)^2$ immediately gives $C_{-2}=\mathrm{tr}(D\mathcal N)=\bra{L}D\ket{R}$, while expanding the denominator $P(z)=\tfrac12 F''(z_*)(z-z_*)^2+O[(z-z_*)^3]$ in Eq.~\eqref{eq:resp} yields $C_{-2}=2G_D(z_*)/F''(z_*)$.

For the perturbed Hamiltonian $\hat H_\epsilon=\hat H+\epsilon D$, using $\partial_\epsilon P_\epsilon(z)\rvert_{\epsilon=0}=-G_D(z)$ to expand the characteristic polynomial near $(z_*,0)$ gives
\begin{equation}
\begin{aligned}
P_\epsilon(z)&=\tfrac12 F''(z_*)(z-z_*)^2-\epsilon G_D(z_*)\\
&\quad+O\!\left[(z-z_*)^3+\epsilon(z-z_*)+\epsilon^2\right].
\end{aligned}
\label{eq:appA-pert}
\end{equation}
The two split roots satisfy $(z_\pm-z_*)^2=2\epsilon G_D(z_*)/F''(z_*)+O(\epsilon^{3/2})$, and their common $O(\epsilon)$ center-of-mass shift cancels upon taking the difference, so $\Delta E^2\equiv(z_+-z_-)^2$ obeys $\tfrac14\partial_\epsilon\Delta E^2\rvert_{\epsilon=0}=2G_D(z_*)/F''(z_*)$, completing the proof of Eq.~\eqref{eq:C2}.
\section{Momentum-space path expansion and geometric multiplicity}\label{app:B}

\subsection*{1. Adjugate path expansion}

In the plane-wave basis $\ket{\nu}$ ($\nu\in\mathbb Z_N$) of Sec.~\ref{sec:duality-twopaths}, $\mathcal K\equiv z-\hat H$ is a cyclic tridiagonal matrix with diagonal entries $z-e_\nu(\phi)$ [Eq.~\eqref{eq:enu}] and sub- and super-diagonal entries $\mathcal K_{\nu+1,\nu}=-\beta$ and $\mathcal K_{\nu-1,\nu}=-\gamma$. By the directed-graph path-expansion theorem for matrix inverses~\cite{Maybee1989}, for any $1\le\kappa\le N-1$, $\mathrm{adj}(\mathcal K)_{\nu+\kappa,\nu}$ is given by the two self-avoiding paths from $\nu$ to $\nu+\kappa$: the forward path of $s=\kappa$ steps and the backward path of $s=N-\kappa$ steps. Each path together with the trace-closing edge forms an $(s+1)$-cycle whose cofactor permutation sign $(-1)^s$ multiplies the product of off-diagonal minus signs $(-1)^s$ to give $+1$ identically for both the $\kappa$-step forward path and the $(N-\kappa)$-step backward path (including odd $N$ where the two step counts have opposite parity). Multiplying each path amplitude by the open-chain principal minor of the complementary unvisited momentum states and summing over $\nu\in\mathbb Z_N$ yields Eq.~\eqref{eq:Gkappa}:
\begin{equation}
G_\kappa(z)=\beta^\kappa A_{N-\kappa-1}(z)+\gamma^{N-\kappa} A_{\kappa-1}(z),
\label{eq:appB-twopath}
\end{equation}
where $A_m(z)$ sums all $N$ open-chain principal minors of $m$ consecutive momentum states [$A_0(z)=N$].

\subsection*{2. Phase independence of \texorpdfstring{$A_m(z)$}{Am(z)}}

Writing $\tau_+\equiv\alpha e^{ia\Phi/N}$, $\tau_-\equiv\eta e^{-ia\Phi/N}$, and the primitive $N$th root of unity $Q\equiv\omega^\mu$, one has $e_\nu=\tau_+ Q^\nu+\tau_- Q^{-\nu}$. Because $A_m(z)$ sums over all starting indices $\nu\in\mathbb Z_N$, shifting $\nu\mapsto\nu+1$ leaves $A_m(z)$ invariant under $(\tau_+,\tau_-)\mapsto(Q\tau_+,Q^{-1}\tau_-)$. An open-chain principal minor of length $m$ has total degree at most $m$ in $(\tau_+,\tau_-)$, so every nonzero monomial $\tau_+^i\tau_-^j$ satisfies $i+j\le m\le N-1<N$; translation invariance requires $Q^{i-j}=1$, which together with $\lvert i-j\rvert<N$ and $Q$ being a primitive $N$th root of unity forces $i=j$. Hence for every $0\le m\le N-1$ (including $w=0$), $A_m(z)$ depends on the hopping parameters solely through $w\equiv\tau_+\tau_-=\alpha\eta$ and is strictly independent of the complex phase $\phi$.

\subsection*{3. Unit geometric multiplicity for odd \texorpdfstring{$N$}{N}}

Let $N=2M+1$ be odd. After reordering real-space sites along the hopping step $a$, the on-site potential reads $v_s=\beta Q^s+\gamma Q^{-s}$ and the off-diagonal hopping entries are $\hat H_{s,s+1}=\tau_+$ and $\hat H_{s+1,s}=\tau_-$. Expanding the off-diagonal adjugate element separated by $M$ steps along the closed lattice ring into its two self-avoiding real-space paths gives
\begin{equation}
\mathrm{adj}(z-\hat H)_{s,s+M}=\tau_+^M L_{s+M+1,s+2M}+\tau_-^{M+1}L_{s+1,s+M-1}.
\label{eq:appB-halfring}
\end{equation}
Viewing Eq.~\eqref{eq:appB-halfring} as a finite Fourier polynomial in $X\equiv Q^s$, the highest harmonics $X^{\pm M}$ arise uniquely in the first term (an open-chain determinant of length $M$) from taking $-\beta Q^{s+l}$ or $-\gamma Q^{-(s+l)}$ across all $M$ diagonal factors, with coefficients $\tau_+^M(-\beta)^M Q^{\sum_{l=M+1}^{2M}l}$ and $\tau_+^M(-\gamma)^M Q^{-\sum_{l=M+1}^{2M}l}$; the second term has length $M-1$ and contains only powers of $X$ of magnitude at most $M-1$, which cannot cancel $X^{\pm M}$. By the linear independence of $\{Q^{ks}\}_{k=-M}^M$, whenever $\tau_+\ne 0$ and $(\beta,\gamma)\ne(0,0)$ there necessarily exists a site $s$ at which $\mathrm{adj}(z-\hat H)_{s,s+M}\ne 0$ [if $\tau_+=0$ and $\tau_-\ne 0$, applying the same argument to $\mathrm{adj}(z-\hat H)_{s+M,s}$ yields the same result]. Thus $\mathrm{rank}(z-\hat H)\ge N-1$: whenever at least one hopping amplitude and at least one on-site potential component are nonzero, every eigenvalue of an odd-site Harper lattice ring has geometric multiplicity $1$ for arbitrary complex parameters. Without assuming symmetry in either the hoppings or the potential, this single argument covers unidirectional and bidirectional Bragg scattering, the fixed-spectrum ring families of Sec.~\ref{sec:iso-family} (including the piecewise joining points), and the unidirectional-hopping boundary $w=0$. In the Hermitian limit, unit geometric multiplicity implies a strictly nondegenerate spectrum, consistent with the theorem that all internal gaps of an odd-site Hermitian commensurate Harper ring are open~\cite{AvilaJitomirskaya2009,vanMouche1989,ChoiElliottYui1990}.

\subsection*{4. Fully unidirectional limit and \texorpdfstring{$N$}{N}th-order EPs}

In the fully unidirectional limit $w=0,\ \gamma=0,\ \beta\ne 0$ (e.g., $\eta=0,\ \alpha\ne 0$) at the coalescence condition $\beta^N+\alpha^N e^{ia\Phi}=0$, one has $P(z)=z^N$, so all $N$ eigenvalues coalesce at $z=0$ with geometric multiplicity $1$ (by Sec.~3 above) to form an $\mathrm{EP}_N$. Here $\gamma=0$ makes each open-chain momentum submatrix triangular, while $\tau_-=0$ together with the $i=j$ result of Sec.~2 gives $A_m(z)=Nz^m$; substituting into Eq.~\eqref{eq:appB-twopath} yields
\begin{equation}
G_\kappa(z)=N\beta^\kappa z^{N-1-\kappa},\qquad R_\kappa(z)=\frac{N\beta^\kappa}{z^{\kappa+1}}.
\label{eq:appB-epn}
\end{equation}
\section{Coalescence branches and pole-order criterion}\label{app:C}

\subsection*{1. Real-flux branches and even-site rings}

Under unidirectional Bragg scattering ($\gamma=0$) with real positive parameters $0<\beta<\alpha$, $\eta\ge 0$, and real magnetic flux $\Phi$, the potential-free ring polynomial $\mathcal D_N(z;w)=2w^{N/2}T_N\bigl(z/(2\sqrt w)\bigr)$ has stationary points at $z_r=2\sqrt w\cos(\pi r/N)$ ($r=1,\dots,N-1$) with stationary values $2(-1)^r w^{N/2}$. Substituting these into Eq.~\eqref{eq:Fback} gives the level-coalescence condition at $z_r$:
\begin{equation}
2(-1)^r w^{N/2}-\beta^N=\alpha^N e^{ia\Phi}+\eta^N e^{-ia\Phi}.
\label{eq:appC-realflux}
\end{equation}
Requiring the imaginary part of the right-hand side to vanish yields three simultaneous-coalescence branches: (i) $a\Phi=\pi$ with $\alpha^{N/2}-\eta^{N/2}=\beta^{N/2}$ [all odd $r$, giving $\eta_-$ in Eq.~\eqref{eq:etaEP}]; (ii) $\eta=\alpha$ with $\cos a\Phi=1-\beta^N/(2\alpha^N)$ (all even $r$); and (iii) $a\Phi=\pi$ with $\eta^{N/2}-\alpha^{N/2}=\beta^{N/2}$ [all odd $r$, giving $\eta_+=\alpha[1+(\beta/\alpha)^{N/2}]^{2/N}$].

For even $N$, the central gap $r=N/2$ ($z_{N/2}=0$) satisfies $e_{\nu+N/2}=-e_\nu$; whenever $\kappa$ is even ($n\equiv N-1-\kappa$ odd), summands in Eq.~\eqref{eq:Gfourier} whose starting indices differ by $N/2$ carry opposite signs and cancel pairwise, forcing $G_\kappa(0)=0$ even when $\kappa\ge n_{N/2}$. Odd $N$ is therefore necessary to exclude extra symmetry cancellations at zero energy.

\subsection*{2. Three-term recurrence for \texorpdfstring{$G_\kappa(z)$}{Gkappa(z)}}

Let $n\equiv N-1-\kappa$ and let $[x^k]f$ denote the coefficient of $x^k$ in a polynomial (or Laurent polynomial) $f$. Because $A_n(z)$ at $\gamma=0$ is independent of $\phi$ (Appendix~\ref{app:B}), setting $\tau_+=wX$ and $\tau_-=X^{-1}$ turns the sum over all starting indices into extraction of the $X^0$ constant term: $A_n(z)=N[X^0]\prod_{j=0}^{n-1}(z-wXQ^j-X^{-1}Q^{-j})$. Writing $p\equiv Q^{-1}$, $l\equiv n-j\in\{1,\dots,n\}$, and $\tau\equiv XQ^n$ (so that $XQ^j=p^l\tau$), factoring out $(-1)^n p^{-\binom{n+1}{2}}\tau^{-n}$ defines the generating polynomial
\begin{equation}
W_w(\tau)\equiv\prod_{l=1}^n\bigl(1-zp^l\tau+wp^{2l}\tau^2\bigr)=\sum_{m=0}^{2n}a_m(z)\tau^m,
\label{eq:appC-W}
\end{equation}
whereby $G_\kappa(z)=\beta^\kappa A_n(z)=N\beta^\kappa(-1)^n p^{-\binom{n+1}{2}}a_n(z)$. Comparing coefficients of $\tau^{k+1}$ in the shift identity $W_w(Q\tau)(1-zp^n\tau+wp^{2n}\tau^2)=W_w(\tau)(1-z\tau+w\tau^2)$ gives $(Q^{k+1}-1)a_{k+1}=z(Q^k p^n-1)a_k-w(Q^{k-1}p^{2n}-1)a_{k-1}$. Defining monic polynomials $P_k(z)\equiv(-1)^k p^{-\binom{k+1}{2}}a_k(z)/\prod_{j=1}^k[(1-p^{n+1-j})/(1-p^j)]$ and setting $h\equiv\pi\mu/N$ yields a dimensionful monic three-term recurrence valid for arbitrary complex $w$ (including $w=0$):
\begin{equation}
\begin{aligned}
P_{k+1}(z)&=zP_k(z)-w\mathcal B_k P_{k-1}(z),\\
\mathcal B_k&=-\frac{\sin(kh)\sin[(2n+1-k)h]}{\sin[(n-k)h]\sin[(n+1-k)h]},
\end{aligned}
\label{eq:appC-monic}
\end{equation}
with $P_0=1$, $P_1=z$, and $G_\kappa(z)=N\beta^\kappa P_n(z)$ [reducing to $P_n(z)=z^n$ at $w=0$]. Upon nondimensionalizing via $y=z/\sqrt w$, $P_n$ coincides with the finite-degree monic continuous $q$-ultraspherical (Rogers) polynomial $C_n(y/2;Q^{-n}\mid Q)$ ($n<N$ keeps all denominators nonzero)~\cite{SpiridonovZhedanov1996,CazaresVanDiejen2025}.

\subsection*{3. Pole-order criterion for \texorpdfstring{$\mu=1$}{mu=1}}

Setting $\mu=1$ and $w=1$ first (general $w\ne 0$ follows by rescaling $z\mapsto z/\sqrt w$), define the even integer $\rho\equiv N-1-2\kappa=2n-(N-1)$. Across $1\le k\le n-1$, one has $\mathcal B_k>0$ for $k<\rho$, $\mathcal B_\rho=0$ at $k=\rho$, and $\mathcal B_k<0$ for $k>\rho$. Thus whenever $\rho\ge 2$, the recurrence~\eqref{eq:appC-monic} decouples at $k=\rho$ ($P_{\rho+1}=zP_\rho$) and factorizes as
\begin{equation}
P_n(z)=P_\rho(z)\,S_\kappa(z),
\label{eq:appC-fact}
\end{equation}
where $S_i(z)$ ($0\le i\le\kappa,\ S_0=1,\ S_1=z$) obeys the positive-coefficient recurrence $S_{i+1}=zS_i+b_iS_{i-1}$ with $b_i\equiv-\mathcal B_{\rho+i}>0$. Induction gives $S_i(z)>0$ for all $z>0$, and definite parity $S_\kappa(-z)=(-1)^\kappa S_\kappa(z)$ implies $S_\kappa(z)\ne 0$ for every nonzero real $z\ne 0$ [when $\rho\le 0$, $-\mathcal B_k>0$ holds along the entire chain, similarly giving $P_n(z)\ne 0$ for all real $z\ne 0$]. For odd $N$, every $z_r=2\cos(\pi r/N)$ is nonzero, so $S_\kappa(z_r)\ne 0$; meanwhile, as shown in Sec.~\ref{sec:onepath-select}, the $\rho$ distinct real energies $z_r$ with $\kappa<r<N-\kappa$ are all zeros of $P_n(z)$ and must therefore account for all $\rho$ roots of the degree-$\rho$ monic polynomial $P_\rho(z)$, uniquely fixing $P_\rho(z)=\prod_{r=\kappa+1}^{N-1-\kappa}(z-z_r)$. This simultaneously proves for $\mu=1$ that $z_r$ is a simple root of $G_\kappa(z)$ [$G_\kappa'(z_r)\ne 0$, leaving a nonzero first-order residue] when $\kappa<n_r$, and that $G_\kappa(z_r)\ne 0$ (preserving the double pole) when $\kappa\ge n_r$.

\subsection*{4. General \texorpdfstring{$\mu$}{mu} and leading splitting coefficients}

\emph{Primitive-root-of-unity substitution lemma.} For any rational quantity constructed from $e_s(\phi_r)=2\sqrt w\cos[\pi(r+2\mu s)/N]$—encompassing $G_\kappa(z_r)$, $G_\kappa'(z_r)$, and $K_r(\kappa)$, $c_m$, $\mathcal W_0$ in Appendix~\ref{app:D2}—after factoring out nonzero scales $\beta$ and $\sqrt w$, we use $L=(N+1)/2$ for odd $N$ [$2L\equiv 1\pmod N$] to write $e_s(\phi_r)/\sqrt w=(-1)^r(\omega^{Lr+\mu s}+\omega^{-Lr-\mu s})$, expressing both numerator and nonzero denominator as integer-coefficient polynomials in $\omega$. Choosing $r_1\in\{j,N-j\}$ [$\mu j\equiv r\pmod N$] of the same parity as $r$ so that $\mu r_1\equiv\pm r\pmod N$, we apply the primitive-root substitution $\omega\mapsto\omega^\mu$ (paired with $s\mapsto -s$ for the minus sign); because all primitive $N$th roots of unity share the same cyclotomic minimal polynomial over $\mathbb Q$, a nonvanishing numerator at $\mu=1$ (gap $r_1$) implies nonvanishing at every coprime $\mu$ (gap $r$), extending Eq.~\eqref{eq:select} and the nonvanishing of perturbative coefficients to arbitrary coprime $(a,b)$.

\emph{Proof of $\mathcal W_0\ne 0$ for $\gcd(r,N)=1$.} At the reference phase $\phi_r=\pi r/N$, write $E_s\equiv z_r-e_s(\phi_r)$ and the full interior detuning product $\Pi\equiv\prod_{s\ne 0,-j}E_s$. In $\mathcal W_0$ (Appendix~\ref{app:D2}), every lowest-order backward coupling path along an arc of length $\delta\in\{n_r,N-n_r\}$ achieving $\lceil\delta/\kappa\rceil=q$ consists of $q$ jumps of $-\kappa$ steps and $q\kappa-\delta$ steps of $+1$; after normalizing by $\Pi$, the denominator of every such path contains $(\delta-1)+(q+q\kappa-\delta-1)=q(\kappa+1)-2$ interior detuning factors, independent of $\delta$. When $\gcd(r,N)=1$, choosing $\lambda r\equiv 1\pmod N$ for odd $r$ maps $\omega\mapsto\omega^\lambda$ to the top gap $r'=1$ where all $E_s>0$ (so all path contributions are strictly positive), whereas choosing $\lambda r\equiv -1\pmod N$ for even $r$ maps to the bottom gap $r'=N-1$ where all $E_s<0$ [so all paths share the common sign $(-1)^{q(\kappa+1)-2}$]. Hence $\mathcal W_0\ne 0$ for every gap with $\gcd(r,N)=1$ and every $1\le\kappa\le N-1$.
\section{Gap symmetry and asymptotic level splitting}\label{app:D}

\subsection{Spectral decomposition and gap sign reversal}\label{app:D1}

Applying Eq.~\eqref{eq:appA-sep} of Appendix~\ref{app:A} to the cyclic tridiagonal matrix in the plane-wave basis and denoting the non-winding open-chain combination by $\bar A(z;\phi,V^2)$ gives $P(z,\Phi)=\bar A(z;\phi,V^2)-\beta^N-\gamma^N$. Comparing with the real-space decomposition~\eqref{eq:twoterm} and defining
\begin{equation}
F_0(z)\equiv F(z)+\beta^N+\gamma^N=\bar A(z;\phi,V^2)+2w^{N/2}\cos N\phi,
\label{eq:appD-F0}
\end{equation}
the right-hand side depends on the on-site potential amplitudes only through $V^2=\beta\gamma$, while the left-hand side is independent of $\phi$; both sides therefore depend solely on $(z,w,V^2)$ (with $w=0$ covered by continuity), proving Eq.~\eqref{eq:F0}~\cite{JitomirskayaMarx2012,KloppOltman2026}.

Under the transformation $(z,\phi)\mapsto(-z,\phi+\pi)$, $e_\nu(\phi+\pi)=-e_\nu(\phi)$ implies $A_m(-z)=(-1)^m A_m(z)$; for odd $N$, one further has $\bar A(-z;\phi+\pi)=-\bar A(z;\phi)$ and $\cos N(\phi+\pi)=-\cos N\phi$, yielding $F_0(-z)=-F_0(z)$. Stationary points of $F_0(z)$ thus occur in symmetric pairs $\pm z_*$ with $F_0''(-z_*)=-F_0''(z_*)$. Substituting into Eq.~\eqref{eq:Cfamily} gives $X_m(-z_*)=(-1)^{N-m}X_m(z_*)$, and because $(-1)^N=-1$ for odd $N$, one obtains $X_\kappa(-z_*)X_{N-\kappa}(-z_*)=-X_\kappa(z_*)X_{N-\kappa}(z_*)$, proving that whenever $X_\kappa X_{N-\kappa}\ne 0$, exactly one of the two fixed-spectrum ring families constructed at $+z_*$ and $-z_*$ via Eq.~\eqref{eq:Tdef} undergoes out-of-phase path cancellation at a real $\theta_0$.

\subsection{Asymptotic splitting at small \texorpdfstring{$\gamma$}{gamma}}\label{app:D2}

\emph{Step 1: Exact quadratic identity for the resonant pair.} Fix $0<\beta<\alpha$, $a\Phi=\pi$, an odd gap $r$, and the reference phase $\phi_r=\pi r/N$. The pair of momentum states of equal energy $\nu_1=0$ and $\nu_2=-j$ [$1\le j\le N-1,\ \mu j\equiv r\pmod N$] divides the periodic Brillouin zone into the $n_r$-step short arc $I_-$ (interior $I_-^\circ$) and the $(N-n_r)$-step long arc $I_+$ (interior $I_+^\circ$). Denote the full intermediate set by $J=I_-^\circ\cup I_+^\circ$, the detunings by $E_s\equiv z_r-e_s$, the frequency shift by $t\equiv z-z_r$ (diagonal entries $z-e_s=E_s+t$), $\Pi_r^{\rm int}\equiv\prod_{s\in I_-^\circ}E_s$, and $U_{\rm L}\equiv\prod_{s\in I_+^\circ}E_s$, so that $\Pi\equiv\Pi_r^{\rm int}U_{\rm L}=\tfrac12 F_0''(z_r)\rvert_{V=0}\ne 0$.

Define the auxiliary matrix at the reference phase $\phi_r$, $K\equiv\mathrm{diag}[z-e_s(\phi_r)]-\beta u-\gamma u^{-1}-\epsilon u^{-\kappa}$ (merging coinciding edges at $\kappa=1,N-1$ into a single weighted edge). Because an on-site perturbation leaves the real-space flux term $c(\Phi)$ unchanged whereas $\det K$ carries the reference-phase circuit $-c_{\rm aux}$ instead of $-c(\Phi)$, one has $P_\epsilon(z)=\det K+\Lambda$ with $\Lambda\equiv c_{\rm aux}-c(\Phi)$ and $c_{\rm aux}\equiv 2w^{N/2}\cos(N\phi_r)=2(-1)^r w^{N/2}$. The reflection operator swapping the two resonant states, $\mathcal R\ket s=\ket{-j-s}$, enforces transpose symmetry $K^T=\mathcal R K\mathcal R$; writing $a_{11}=\det K[J\cup\{\nu_2\}]$ linearly in the second resonant diagonal entry $t$ as $a_{11}=tU+\chi$ [$U\equiv\det K[J]$, with $\chi$ independent of that diagonal entry] then guarantees $a_{11}=a_{22}=tU+\chi$. Letting $a_{12}\equiv\mathrm{adj}(K)_{\nu_1,\nu_2}$ and $a_{21}\equiv\mathrm{adj}(K)_{\nu_2,\nu_1}$, the order-$2$ Desnanot--Jacobi identity $U\det K=a_{11}a_{22}-a_{12}a_{21}$ yields
\begin{equation}
U\,P_\epsilon(z)=(tU+\chi)^2-\bigl(a_{12}a_{21}-\Lambda U\bigr).
\label{eq:appD-DJ}
\end{equation}

\emph{Step 2: Path step-count lemma and short-arc recurrence.} Unfolding the periodic Brillouin zone onto $\mathbb Z$ to track net displacement ($+1$ step of weight $\beta$, $-1$ step of weight $\gamma$, $-\kappa$ step of weight $\epsilon$) and setting $q\equiv\lceil n_r/\kappa\rceil$, self-avoiding paths obey three properties: (a) any path of positive net displacement consists exclusively of $+1$ steps; (b1) at $\gamma=0$, lowest-order backward paths along an arc $\delta\in\{n_r,N-n_r\}$ achieving $q_\delta=\lceil\delta/\kappa\rceil=q$ contain $q$ jumps of $-\kappa$ and $q\kappa-\delta<\kappa$ steps of $+1$, and since $q\kappa<N$ always holds, no nonempty proper subpath has net displacement $0$ or $\pm N$, so these paths are automatically self-avoiding; (b2) among mixed backward paths combining $m$ jumps of $-\kappa$ with $-1$ potential steps ($1\le m\le q-1,\ m\kappa<n_r$), minimizing the power of $\gamma$ at fixed $\epsilon^m$ excludes $+1$ steps, leaving purely monotonic short-arc paths of $m$ jumps of $-\kappa$ and $n_r-m\kappa$ steps of $-1$ (likewise self-avoiding); (c) once $\{\nu_1,\nu_2\}$ are deleted, $+1$ steps cannot cross the deleted endpoints, so any self-avoiding closed loop visiting interiors of both $I_-$ and $I_+$ must wind in the negative direction with $m\kappa+p_-\ge N>n_r$ for $m$ jumps of $-\kappa$ and $p_-$ steps of $-1$ ($p_-=0,\ m\ge q+1$ at $\gamma=0$).

Labeling momentum sites along the backward ($-1$) direction of the short arc as $0,\dots,n_r$ with interior detunings $E_1,\dots,E_{n_r-1}$, let $L_\ell$ record the cumulative monotonic backward path weight at $z_r$ after $\ell$ short-arc steps in the adjugate cofactor (including the unvisited interior detuning factors skipped over by each $-\kappa$ jump, so the leading short-arc backward adjugate entry equals $L_{n_r}U_{\rm L}$; $L_0=1$, $L_{<0}=0$, empty product $=1$ for $\kappa=1$). Then $L_\ell$ satisfies
\begin{equation}
L_\ell=\gamma L_{\ell-1}+\epsilon\Biggl(\prod_{i=\ell-\kappa+1}^{\ell-1}E_i\Biggr)L_{\ell-\kappa}.
\label{eq:appD-Lrec}
\end{equation}
On a neighborhood of $z_r$ where $U\ne 0$, define $B_\epsilon(z)\equiv a_{12}a_{21}/U-\beta^N$, $x_\epsilon(z)\equiv t+\chi/U$ [subscript $0$ below denotes $\epsilon=0$, corresponding to the unperturbed EP energy $z_*$ at $\eta=\eta_r(\gamma)$], and the scale sum $S\equiv\sum_{m=1}^{q-1}\lvert\gamma\rvert^{n_r-m\kappa}\lvert\epsilon\rvert^m+\lvert\epsilon\rvert^q$ at fixed reference scale $\beta$, casting the characteristic polynomial into $P_\epsilon=Ux_\epsilon^2-B_\epsilon+\Lambda-\beta^N$. Splitting $a_{12}$ and $a_{21}$ into pure forward terms $\beta^{n_r}U_+,\ \beta^{N-n_r}U_-$ ($U_\pm\equiv\det K[I_\pm^\circ]$) plus backward-step contributions expands $a_{12}a_{21}$ cleanly: the product of the two pure forward terms gives $\beta^N(U_+U_--U)/U$, where loops confined to a single arc cancel identically while inter-arc loops are $O[(\gamma+\epsilon)S]$ by property~(c); the product of two backward terms has total step count at least $N$ and yields $\gamma^N$ at $\epsilon=0$ (which cancels identically in $B_\epsilon-B_0$) plus $O[(\gamma+\epsilon)S]$ for $\epsilon$-dependent terms; and the forward-backward cross terms yield $B_0=O(\gamma^{n_r})$ by (b1)--(b2). Extracting the $1\le m\le q-1$ short-arc mixed backward terms from $L_{n_r}$, grouping all $m=q$ pure-perturbation lowest-order paths into $\mathcal W_0\equiv[\epsilon^q]B_\epsilon(z_r)\rvert_{\gamma=0,w=w_-}/\Pi$ (without double-counting the $\epsilon^q$ term of $L_{n_r}$ when $n_r=q\kappa$), and incorporating $z-e_s=E_s+t$ yields $B_\epsilon(z)-B_0(z)=(\beta^{n_r}U_{\rm L}/\Pi_r^{\rm int})\sum_{m=1}^{q-1}\bigl([\gamma^{n_r-m\kappa}\epsilon^m]L_{n_r}\bigr)\gamma^{n_r-m\kappa}\epsilon^m+\mathcal W_0\Pi\epsilon^q+O[(\lvert t\rvert+\gamma+\epsilon)S]$.

\emph{Step 3: Tracking the shifted stationary point to invert the eigenvalue splitting.} Fixing the ring on the coalescence branch $\eta=\eta_r(\gamma)$, we derive the splitting in three substeps. First, because $P_0(z_*)=P_0'(z_*)=0$ and $P_0''(z_*)=2\Pi[1+O(\gamma)]\ne 0$ at $\epsilon=0$, the implicit function theorem gives a unique smoothly shifted stationary point $z_c(\epsilon)=z_*+O(\epsilon)$ solving $P_\epsilon'(z_c)=0$; from $B_0'=O(\gamma^{n_r})$ one finds $x_0(z_*)=O(\gamma^{n_r})$, which upon substitution into the threshold equation proves $\eta_r(\gamma)-\eta_-=O(\gamma^{n_r})$ [since $\chi_0/U_0=O(\gamma)$ gives $z_*-z_r=O(\gamma)$, one has $t_c\equiv z_c-z_r=O(\gamma+\epsilon)$ so all leading coefficients evaluate at $w_-=\alpha\eta_-$], together with $x_\epsilon(z_c)-x_0(z_*)=O(S+\epsilon\gamma^{n_r})$.

Second, evaluating the characteristic polynomial at the shifted stationary point, $\mathcal P_c(\epsilon)\equiv P_\epsilon(z_c(\epsilon))$ [$\mathcal P_c(0)=0$], the increment bounds $U(z_c)x_\epsilon(z_c)^2-U(z_*)x_0(z_*)^2=O(\epsilon\gamma^{2n_r}+\gamma^{n_r}S+S^2)\subset O[(\gamma+\epsilon)S]$ and $B_0(z_c)-B_0(z_*)=O(\epsilon\gamma^{n_r})\subset O[(\gamma+\epsilon)S]$ immediately give $\mathcal P_c(\epsilon)=-[B_\epsilon(z_c)-B_0(z_c)]+O[(\gamma+\epsilon)S]$.

Third, writing $P_\epsilon(z)=\mathcal P_c(\epsilon)+(z-z_c)^2A_\epsilon(z)$ near $z_c$ with $A_\epsilon(z_c)=\tfrac12 P_\epsilon''(z_c)=\Pi[1+O(\gamma+\epsilon)]\ne 0$, introducing the local analytic coordinate $v=(z-z_c)\sqrt{A_\epsilon(z)}=\pm\sqrt{-\mathcal P_c(\epsilon)}$ to invert the two roots and taking their difference cancels all even shifts automatically, giving $\Delta E^2=-4\mathcal P_c(\epsilon)/A_\epsilon(z_c)+O[\mathcal P_c(\epsilon)^2]$ and hence
\begin{equation}
\Delta E^2(\epsilon;\gamma)=\sum_{m=1}^{q-1}c_m\gamma^{n_r-m\kappa}\epsilon^m+4\mathcal W_0\epsilon^q+O\!\bigl[(\gamma+\epsilon)S\bigr],
\label{eq:app-cross-gen}
\end{equation}
with mixed backward-path coefficients $c_m\equiv\frac{4\beta^{n_r}}{(\Pi_r^{\rm int})^2}[\gamma^{n_r-m\kappa}\epsilon^m]L_{n_r}$. For $\mu=1$, all short-arc interior detunings $E_i$ share the same sign so no cancellation occurs in $L_{n_r}$; the primitive-root substitution lemma of Appendix~\ref{app:C} then implies $c_m\ne 0$ for every coprime $\mu$.

\emph{Step 4: Corollaries and analytical examples.} (1) Setting $\gamma=0$ yields Eq.~\eqref{eq:split} [$q=1$ recovers square-root splitting~\cite{BidSchomerus2025}; by contrast, for a generic $2\times 2$ second-order EP $H_0=\bigl(\begin{smallmatrix}0&1\\0&0\end{smallmatrix}\bigr)$ perturbed by $\mathrm{diag}(1,-1)$, $C_{-2}=0$ yet linear splitting $\Delta E=2\epsilon$ persists]. (2) Matching the $O(\epsilon)$ term at fixed $\gamma>0$ against Eq.~\eqref{eq:C2}~\cite{BidSchomerus2025} gives $K_r(\kappa)=[\gamma^{n_r-\kappa}\epsilon]L_{n_r}/(\Pi_r^{\rm int})^2\ne 0$ and Eq.~\eqref{eq:endpoint}. (3) For $\kappa=1$, $L_{n_r}=(\gamma+\epsilon)^{n_r}$ has same-sign terms, turning the additive error uniformly into a relative error and yielding Eq.~\eqref{eq:crossover_k1}. (4) For $2\le\kappa<n_r$ ($\mathcal W_0\ne 0$), when $q=2$ or $n_r=q\kappa$, Eq.~\eqref{eq:app-cross-gen} exhibits a single crossover scale $\epsilon_c\propto\gamma^{n_r-(q-1)\kappa}$: for $(N,r,\kappa)=(7,3,2)$ [$a=b=1,\ \alpha=1,\ \beta=0.8,\ q=2$, Fig.~\ref{fig:3}(b)], $\mathcal W_0\approx -0.06958$ and $K_3(2)\approx -1.04081$ share the same sign, giving $\epsilon_c\simeq\lvert\beta^3 K_3(2)/\mathcal W_0\rvert\gamma\approx 7.66\gamma$. When $q\ge 3$ and $n_r$ is not an integer multiple of $\kappa$ [$1\le r_0\equiv n_r-(q-1)\kappa\le\kappa-1$], the $m=q-1$ term dominates across $\gamma^\kappa\ll\epsilon\ll\gamma^{r_0}$ to open an intermediate plateau of slope $(q-1)/2$: for $(11,5,2)$ [$a=b=1,\ n_5=5,\ q=3,\ \gcd(5,11)=1$], the $m=2$ term opens a slope-$1$ plateau across $\gamma^2\ll\epsilon\ll\gamma$, producing a two-stage $1/2\to 1\to 3/2$ crossover.

Finally, for real parameters, whenever rescaling $\epsilon=\gamma^p x$ into a balancing regime of Eq.~\eqref{eq:app-cross-gen} yields a reduced leading polynomial $H(x)$ (after factoring out $\epsilon$ and the common power of $\gamma$) with a simple positive root $x_0>0$ [$H(x_0)=0,\ H'(x_0)\ne 0$], the real-analytic implicit function theorem together with $P_\epsilon''\ne 0$ and $\mathrm{adj}\ne 0$ guarantees that the split levels re-coalesce at a true re-entrant second-order EP $\epsilon_*(\gamma)=\gamma^p[x_0+o(1)]$ of unit geometric multiplicity. Explicitly, for $N=9,\ a=1,\ b=2$ ($\mu=2$), $r=3,\ \kappa=2$ ($j=6,\ n_3=3,\ q=2$) in units of $\sqrt{w_-}=1$, the short-arc interior detuning $\delta_{\rm in}=1-2\cos(7\pi/9)>0$ and the adjacent exterior detuning $\delta_{\rm out}=1-2\cos(\pi/9)<0$ yield opposite-sign coefficients $K_3(2)=2/\delta_{\rm in}^3>0$ and $\mathcal W_0=\beta^4(\delta_{\rm out}+2\delta_{\rm in})/(\delta_{\rm in}^4\delta_{\rm out})<0$, reducing Eq.~\eqref{eq:app-cross-gen} to
\begin{equation}
\Delta E^2=4\epsilon\bigl[\beta^3 K_3(2)\gamma+\mathcal W_0\epsilon\bigr]+O\!\bigl[(\gamma+\epsilon)(\gamma\epsilon+\epsilon^2)\bigr],
\label{eq:appD-n9}
\end{equation}
so rescaling $\epsilon=\gamma x$ locates a true re-entrant second-order EP at $\epsilon_*(\gamma)/\gamma\to -2\delta_{\rm in}\delta_{\rm out}/[\beta(\delta_{\rm out}+2\delta_{\rm in})]$ ($\approx 1.064$ at $\beta=\sqrt{w_-}=1$), across which the splitting switches between real and complex-conjugate eigenvalues [Fig.~\ref{fig:3}(c)].


\begin{thebibliography}{64}%
\makeatletter
\providecommand \@ifxundefined [1]{%
 \@ifx{#1\undefined}
}%
\providecommand \@ifnum [1]{%
 \ifnum #1\expandafter \@firstoftwo
 \else \expandafter \@secondoftwo
 \fi
}%
\providecommand \@ifx [1]{%
 \ifx #1\expandafter \@firstoftwo
 \else \expandafter \@secondoftwo
 \fi
}%
\providecommand \natexlab [1]{#1}%
\providecommand \enquote  [1]{``#1''}%
\providecommand \bibnamefont  [1]{#1}%
\providecommand \bibfnamefont [1]{#1}%
\providecommand \citenamefont [1]{#1}%
\providecommand \href@noop [0]{\@secondoftwo}%
\providecommand \href [0]{\begingroup \@sanitize@url \@href}%
\providecommand \@href[1]{\@@startlink{#1}\@@href}%
\providecommand \@@href[1]{\endgroup#1\@@endlink}%
\providecommand \@sanitize@url [0]{\catcode `\\12\catcode `\$12\catcode
  `\&12\catcode `\#12\catcode `\^12\catcode `\_12\catcode `\%12\relax}%
\providecommand \@@startlink[1]{}%
\providecommand \@@endlink[0]{}%
\providecommand \url  [0]{\begingroup\@sanitize@url \@url }%
\providecommand \@url [1]{\endgroup\@href {#1}{\urlprefix }}%
\providecommand \urlprefix  [0]{URL }%
\providecommand \Eprint [0]{\href }%
\providecommand \doibase [0]{https://doi.org/}%
\providecommand \selectlanguage [0]{\@gobble}%
\providecommand \bibinfo  [0]{\@secondoftwo}%
\providecommand \bibfield  [0]{\@secondoftwo}%
\providecommand \translation [1]{[#1]}%
\providecommand \BibitemOpen [0]{}%
\providecommand \bibitemStop [0]{}%
\providecommand \bibitemNoStop [0]{.\EOS\space}%
\providecommand \EOS [0]{\spacefactor3000\relax}%
\providecommand \BibitemShut  [1]{\csname bibitem#1\endcsname}%
\let\auto@bib@innerbib\@empty
\bibitem [{\citenamefont {Heiss}(2012)}]{Heiss2012}%
  \BibitemOpen
  \bibfield  {author} {\bibinfo {author} {\bibfnamefont {W.~D.}\ \bibnamefont
  {Heiss}},\ }\href {https://doi.org/10.1088/1751-8113/45/44/444016} {\bibfield
   {journal} {\bibinfo  {journal} {J. Phys. A: Math. Theor.}\ }\textbf
  {\bibinfo {volume} {45}},\ \bibinfo {pages} {444016} (\bibinfo {year}
  {2012})}\BibitemShut {NoStop}%
\bibitem [{\citenamefont {Miri}\ and\ \citenamefont
  {Al{\`u}}(2019)}]{Miri2019}%
  \BibitemOpen
  \bibfield  {author} {\bibinfo {author} {\bibfnamefont {M.-A.}\ \bibnamefont
  {Miri}}\ and\ \bibinfo {author} {\bibfnamefont {A.}~\bibnamefont {Al{\`u}}},\
  }\href {https://doi.org/10.1126/science.aar7709} {\bibfield  {journal}
  {\bibinfo  {journal} {Science}\ }\textbf {\bibinfo {volume} {363}},\ \bibinfo
  {pages} {eaar7709} (\bibinfo {year} {2019})}\BibitemShut {NoStop}%
\bibitem [{\citenamefont {Bergholtz}\ \emph {et~al.}(2021)\citenamefont
  {Bergholtz}, \citenamefont {Budich},\ and\ \citenamefont
  {Kunst}}]{Bergholtz2021}%
  \BibitemOpen
  \bibfield  {author} {\bibinfo {author} {\bibfnamefont {E.~J.}\ \bibnamefont
  {Bergholtz}}, \bibinfo {author} {\bibfnamefont {J.~C.}\ \bibnamefont
  {Budich}},\ and\ \bibinfo {author} {\bibfnamefont {F.~K.}\ \bibnamefont
  {Kunst}},\ }\href {https://doi.org/10.1103/RevModPhys.93.015005} {\bibfield
  {journal} {\bibinfo  {journal} {Rev. Mod. Phys.}\ }\textbf {\bibinfo {volume}
  {93}},\ \bibinfo {pages} {015005} (\bibinfo {year} {2021})}\BibitemShut
  {NoStop}%
\bibitem [{\citenamefont {Pick}\ \emph {et~al.}(2017)\citenamefont {Pick},
  \citenamefont {Zhen}, \citenamefont {Miller}, \citenamefont {Hsu},
  \citenamefont {Hernandez}, \citenamefont {Rodriguez}, \citenamefont
  {Solja\v{c}i\'c},\ and\ \citenamefont {Johnson}}]{Pick2017}%
  \BibitemOpen
  \bibfield  {author} {\bibinfo {author} {\bibfnamefont {A.}~\bibnamefont
  {Pick}}, \bibinfo {author} {\bibfnamefont {B.}~\bibnamefont {Zhen}}, \bibinfo
  {author} {\bibfnamefont {O.~D.}\ \bibnamefont {Miller}}, \bibinfo {author}
  {\bibfnamefont {C.~W.}\ \bibnamefont {Hsu}}, \bibinfo {author} {\bibfnamefont
  {F.}~\bibnamefont {Hernandez}}, \bibinfo {author} {\bibfnamefont {A.~W.}\
  \bibnamefont {Rodriguez}}, \bibinfo {author} {\bibfnamefont {M.}~\bibnamefont
  {Solja\v{c}i\'c}},\ and\ \bibinfo {author} {\bibfnamefont {S.~G.}\
  \bibnamefont {Johnson}},\ }\href {https://doi.org/10.1364/OE.25.012325}
  {\bibfield  {journal} {\bibinfo  {journal} {Opt. Express}\ }\textbf {\bibinfo
  {volume} {25}},\ \bibinfo {pages} {12325} (\bibinfo {year}
  {2017})}\BibitemShut {NoStop}%
\bibitem [{\citenamefont {Hodaei}\ \emph {et~al.}(2017)\citenamefont {Hodaei},
  \citenamefont {Hassan}, \citenamefont {Wittek}, \citenamefont
  {Garcia-Gracia}, \citenamefont {El-Ganainy}, \citenamefont
  {Christodoulides},\ and\ \citenamefont {Khajavikhan}}]{Hodaei2017}%
  \BibitemOpen
  \bibfield  {author} {\bibinfo {author} {\bibfnamefont {H.}~\bibnamefont
  {Hodaei}}, \bibinfo {author} {\bibfnamefont {A.~U.}\ \bibnamefont {Hassan}},
  \bibinfo {author} {\bibfnamefont {S.}~\bibnamefont {Wittek}}, \bibinfo
  {author} {\bibfnamefont {H.}~\bibnamefont {Garcia-Gracia}}, \bibinfo {author}
  {\bibfnamefont {R.}~\bibnamefont {El-Ganainy}}, \bibinfo {author}
  {\bibfnamefont {D.~N.}\ \bibnamefont {Christodoulides}},\ and\ \bibinfo
  {author} {\bibfnamefont {M.}~\bibnamefont {Khajavikhan}},\ }\href
  {https://doi.org/10.1038/nature23280} {\bibfield  {journal} {\bibinfo
  {journal} {Nature}\ }\textbf {\bibinfo {volume} {548}},\ \bibinfo {pages}
  {187} (\bibinfo {year} {2017})}\BibitemShut {NoStop}%
\bibitem [{\citenamefont {Wiersig}(2023)}]{Wiersig2023}%
  \BibitemOpen
  \bibfield  {author} {\bibinfo {author} {\bibfnamefont {J.}~\bibnamefont
  {Wiersig}},\ }\href {https://doi.org/10.1103/PhysRevResearch.5.033042}
  {\bibfield  {journal} {\bibinfo  {journal} {Phys. Rev. Research}\ }\textbf
  {\bibinfo {volume} {5}},\ \bibinfo {pages} {033042} (\bibinfo {year}
  {2023})}\BibitemShut {NoStop}%
\bibitem [{\citenamefont {Wang}\ \emph {et~al.}(2020)\citenamefont {Wang},
  \citenamefont {Lai}, \citenamefont {Yuan}, \citenamefont {Suh},\ and\
  \citenamefont {Vahala}}]{WangVahala2020}%
  \BibitemOpen
  \bibfield  {author} {\bibinfo {author} {\bibfnamefont {H.}~\bibnamefont
  {Wang}}, \bibinfo {author} {\bibfnamefont {Y.-H.}\ \bibnamefont {Lai}},
  \bibinfo {author} {\bibfnamefont {Z.}~\bibnamefont {Yuan}}, \bibinfo {author}
  {\bibfnamefont {M.-G.}\ \bibnamefont {Suh}},\ and\ \bibinfo {author}
  {\bibfnamefont {K.}~\bibnamefont {Vahala}},\ }\href
  {https://doi.org/10.1038/s41467-020-15341-6} {\bibfield  {journal} {\bibinfo
  {journal} {Nat. Commun.}\ }\textbf {\bibinfo {volume} {11}},\ \bibinfo
  {pages} {1610} (\bibinfo {year} {2020})}\BibitemShut {NoStop}%
\bibitem [{\citenamefont {Loughlin}\ and\ \citenamefont
  {Sudhir}(2024)}]{LoughlinSudhir2024}%
  \BibitemOpen
  \bibfield  {author} {\bibinfo {author} {\bibfnamefont {H.}~\bibnamefont
  {Loughlin}}\ and\ \bibinfo {author} {\bibfnamefont {V.}~\bibnamefont
  {Sudhir}},\ }\href {https://doi.org/10.1103/PhysRevLett.132.243601}
  {\bibfield  {journal} {\bibinfo  {journal} {Phys. Rev. Lett.}\ }\textbf
  {\bibinfo {volume} {132}},\ \bibinfo {pages} {243601} (\bibinfo {year}
  {2024})}\BibitemShut {NoStop}%
\bibitem [{\citenamefont {Zheng}\ and\ \citenamefont
  {Chong}(2025)}]{ZhengChong2025}%
  \BibitemOpen
  \bibfield  {author} {\bibinfo {author} {\bibfnamefont {X.}~\bibnamefont
  {Zheng}}\ and\ \bibinfo {author} {\bibfnamefont {Y.~D.}\ \bibnamefont
  {Chong}},\ }\href {https://doi.org/10.1103/PhysRevLett.134.133801} {\bibfield
   {journal} {\bibinfo  {journal} {Phys. Rev. Lett.}\ }\textbf {\bibinfo
  {volume} {134}},\ \bibinfo {pages} {133801} (\bibinfo {year}
  {2025})}\BibitemShut {NoStop}%
\bibitem [{\citenamefont {Hashemi}\ \emph {et~al.}(2022)\citenamefont
  {Hashemi}, \citenamefont {Busch}, \citenamefont {Christodoulides},
  \citenamefont {{\"O}zdemir},\ and\ \citenamefont {El-Ganainy}}]{Hashemi2022}%
  \BibitemOpen
  \bibfield  {author} {\bibinfo {author} {\bibfnamefont {A.}~\bibnamefont
  {Hashemi}}, \bibinfo {author} {\bibfnamefont {K.}~\bibnamefont {Busch}},
  \bibinfo {author} {\bibfnamefont {D.~N.}\ \bibnamefont {Christodoulides}},
  \bibinfo {author} {\bibfnamefont {{\c S}.~K.}\ \bibnamefont {{\"O}zdemir}},\
  and\ \bibinfo {author} {\bibfnamefont {R.}~\bibnamefont {El-Ganainy}},\
  }\href {https://doi.org/10.1038/s41467-022-30715-8} {\bibfield  {journal}
  {\bibinfo  {journal} {Nat. Commun.}\ }\textbf {\bibinfo {volume} {13}},\
  \bibinfo {pages} {3281} (\bibinfo {year} {2022})}\BibitemShut {NoStop}%
\bibitem [{\citenamefont {Lu}\ and\ \citenamefont {Ma}(2026)}]{LuMa2026}%
  \BibitemOpen
  \bibfield  {author} {\bibinfo {author} {\bibfnamefont {C.}~\bibnamefont
  {Lu}}\ and\ \bibinfo {author} {\bibfnamefont {G.}~\bibnamefont {Ma}},\ }\href
  {https://doi.org/10.1002/advs.77721} {\bibfield  {journal} {\bibinfo
  {journal} {Adv. Sci.}\ }\textbf {\bibinfo {volume} {13}},\ \bibinfo {pages}
  {e77721} (\bibinfo {year} {2026})}\BibitemShut {NoStop}%
\bibitem [{\citenamefont {Bid}\ and\ \citenamefont
  {Schomerus}(2025)}]{BidSchomerus2025}%
  \BibitemOpen
  \bibfield  {author} {\bibinfo {author} {\bibfnamefont {S.}~\bibnamefont
  {Bid}}\ and\ \bibinfo {author} {\bibfnamefont {H.}~\bibnamefont
  {Schomerus}},\ }\href {https://doi.org/10.1103/physrevresearch.7.023062}
  {\bibfield  {journal} {\bibinfo  {journal} {Phys. Rev. Research}\ }\textbf
  {\bibinfo {volume} {7}},\ \bibinfo {pages} {023062} (\bibinfo {year}
  {2025})}\BibitemShut {NoStop}%
\bibitem [{\citenamefont {Ma}\ and\ \citenamefont
  {Edelman}(1998)}]{MaEdelman1998}%
  \BibitemOpen
  \bibfield  {author} {\bibinfo {author} {\bibfnamefont {Y.}~\bibnamefont
  {Ma}}\ and\ \bibinfo {author} {\bibfnamefont {A.}~\bibnamefont {Edelman}},\
  }\href {https://doi.org/10.1016/S0024-3795(97)00342-X} {\bibfield  {journal}
  {\bibinfo  {journal} {Linear Algebra Appl.}\ }\textbf {\bibinfo {volume}
  {273}},\ \bibinfo {pages} {45} (\bibinfo {year} {1998})}\BibitemShut
  {NoStop}%
\bibitem [{\citenamefont {Seyranian}\ \emph {et~al.}(2005)\citenamefont
  {Seyranian}, \citenamefont {Kirillov},\ and\ \citenamefont
  {Mailybaev}}]{SeyranianKirillovMailybaev2005}%
  \BibitemOpen
  \bibfield  {author} {\bibinfo {author} {\bibfnamefont {A.~P.}\ \bibnamefont
  {Seyranian}}, \bibinfo {author} {\bibfnamefont {O.~N.}\ \bibnamefont
  {Kirillov}},\ and\ \bibinfo {author} {\bibfnamefont {A.~A.}\ \bibnamefont
  {Mailybaev}},\ }\href {https://doi.org/10.1088/0305-4470/38/8/009} {\bibfield
   {journal} {\bibinfo  {journal} {J. Phys. A: Math. Gen.}\ }\textbf {\bibinfo
  {volume} {38}},\ \bibinfo {pages} {1723} (\bibinfo {year}
  {2005})}\BibitemShut {NoStop}%
\bibitem [{\citenamefont {Grom}\ \emph {et~al.}(2025)\citenamefont {Grom},
  \citenamefont {Kullig}, \citenamefont {R\"ontgen},\ and\ \citenamefont
  {Wiersig}}]{Grom2025}%
  \BibitemOpen
  \bibfield  {author} {\bibinfo {author} {\bibfnamefont {D.}~\bibnamefont
  {Grom}}, \bibinfo {author} {\bibfnamefont {J.}~\bibnamefont {Kullig}},
  \bibinfo {author} {\bibfnamefont {M.}~\bibnamefont {R\"ontgen}},\ and\
  \bibinfo {author} {\bibfnamefont {J.}~\bibnamefont {Wiersig}},\ }\href
  {https://doi.org/10.1103/PhysRevResearch.7.023132} {\bibfield  {journal}
  {\bibinfo  {journal} {Phys. Rev. Research}\ }\textbf {\bibinfo {volume}
  {7}},\ \bibinfo {pages} {023132} (\bibinfo {year} {2025})}\BibitemShut
  {NoStop}%
\bibitem [{\citenamefont {Wang}\ and\ \citenamefont {Yan}(2025)}]{WangYan2025}%
  \BibitemOpen
  \bibfield  {author} {\bibinfo {author} {\bibfnamefont {S.-X.}\ \bibnamefont
  {Wang}}\ and\ \bibinfo {author} {\bibfnamefont {Z.}~\bibnamefont {Yan}},\
  }\href {https://doi.org/10.1103/nrg4-gl5z} {\bibfield  {journal} {\bibinfo
  {journal} {Phys. Rev. B}\ }\textbf {\bibinfo {volume} {112}},\ \bibinfo
  {pages} {195125} (\bibinfo {year} {2025})}\BibitemShut {NoStop}%
\bibitem [{\citenamefont {Mandal}(2026)}]{Mandal2026}%
  \BibitemOpen
  \bibfield  {author} {\bibinfo {author} {\bibfnamefont {I.}~\bibnamefont
  {Mandal}},\ }\href {https://doi.org/10.1103/3fxh-7y36} {\bibfield  {journal}
  {\bibinfo  {journal} {Phys. Rev. A}\ }\textbf {\bibinfo {volume} {114}},\
  \bibinfo {pages} {042212} (\bibinfo {year} {2026})},\ \Eprint
  {https://arxiv.org/abs/2603.25603} {arXiv:2603.25603} \BibitemShut {NoStop}%
\bibitem [{\citenamefont {Hatano}\ and\ \citenamefont
  {Nelson}(1996)}]{Hatano1996}%
  \BibitemOpen
  \bibfield  {author} {\bibinfo {author} {\bibfnamefont {N.}~\bibnamefont
  {Hatano}}\ and\ \bibinfo {author} {\bibfnamefont {D.~R.}\ \bibnamefont
  {Nelson}},\ }\href {https://doi.org/10.1103/PhysRevLett.77.570} {\bibfield
  {journal} {\bibinfo  {journal} {Phys. Rev. Lett.}\ }\textbf {\bibinfo
  {volume} {77}},\ \bibinfo {pages} {570} (\bibinfo {year} {1996})}\BibitemShut
  {NoStop}%
\bibitem [{\citenamefont {Yao}\ and\ \citenamefont {Wang}(2018)}]{Yao2018}%
  \BibitemOpen
  \bibfield  {author} {\bibinfo {author} {\bibfnamefont {S.}~\bibnamefont
  {Yao}}\ and\ \bibinfo {author} {\bibfnamefont {Z.}~\bibnamefont {Wang}},\
  }\href {https://doi.org/10.1103/PhysRevLett.121.086803} {\bibfield  {journal}
  {\bibinfo  {journal} {Phys. Rev. Lett.}\ }\textbf {\bibinfo {volume} {121}},\
  \bibinfo {pages} {086803} (\bibinfo {year} {2018})}\BibitemShut {NoStop}%
\bibitem [{\citenamefont {Okuma}\ \emph {et~al.}(2020)\citenamefont {Okuma},
  \citenamefont {Kawabata}, \citenamefont {Shiozaki},\ and\ \citenamefont
  {Sato}}]{Okuma2020}%
  \BibitemOpen
  \bibfield  {author} {\bibinfo {author} {\bibfnamefont {N.}~\bibnamefont
  {Okuma}}, \bibinfo {author} {\bibfnamefont {K.}~\bibnamefont {Kawabata}},
  \bibinfo {author} {\bibfnamefont {K.}~\bibnamefont {Shiozaki}},\ and\
  \bibinfo {author} {\bibfnamefont {M.}~\bibnamefont {Sato}},\ }\href
  {https://doi.org/10.1103/PhysRevLett.124.086801} {\bibfield  {journal}
  {\bibinfo  {journal} {Phys. Rev. Lett.}\ }\textbf {\bibinfo {volume} {124}},\
  \bibinfo {pages} {086801} (\bibinfo {year} {2020})}\BibitemShut {NoStop}%
\bibitem [{\citenamefont {Zhang}\ \emph {et~al.}(2020)\citenamefont {Zhang},
  \citenamefont {Yang},\ and\ \citenamefont {Fang}}]{Zhang2020}%
  \BibitemOpen
  \bibfield  {author} {\bibinfo {author} {\bibfnamefont {K.}~\bibnamefont
  {Zhang}}, \bibinfo {author} {\bibfnamefont {Z.}~\bibnamefont {Yang}},\ and\
  \bibinfo {author} {\bibfnamefont {C.}~\bibnamefont {Fang}},\ }\href
  {https://doi.org/10.1103/PhysRevLett.125.126402} {\bibfield  {journal}
  {\bibinfo  {journal} {Phys. Rev. Lett.}\ }\textbf {\bibinfo {volume} {125}},\
  \bibinfo {pages} {126402} (\bibinfo {year} {2020})}\BibitemShut {NoStop}%
\bibitem [{\citenamefont {Harper}(1955)}]{Harper1955}%
  \BibitemOpen
  \bibfield  {author} {\bibinfo {author} {\bibfnamefont {P.~G.}\ \bibnamefont
  {Harper}},\ }\href {https://doi.org/10.1088/0370-1298/68/10/304} {\bibfield
  {journal} {\bibinfo  {journal} {Proc. Phys. Soc. A}\ }\textbf {\bibinfo
  {volume} {68}},\ \bibinfo {pages} {874} (\bibinfo {year} {1955})}\BibitemShut
  {NoStop}%
\bibitem [{\citenamefont {Hofstadter}(1976)}]{Hofstadter1976}%
  \BibitemOpen
  \bibfield  {author} {\bibinfo {author} {\bibfnamefont {D.~R.}\ \bibnamefont
  {Hofstadter}},\ }\href {https://doi.org/10.1103/PhysRevB.14.2239} {\bibfield
  {journal} {\bibinfo  {journal} {Phys. Rev. B}\ }\textbf {\bibinfo {volume}
  {14}},\ \bibinfo {pages} {2239} (\bibinfo {year} {1976})}\BibitemShut
  {NoStop}%
\bibitem [{\citenamefont {Aubry}\ and\ \citenamefont
  {Andr\'{e}}(1980)}]{Aubry1980}%
  \BibitemOpen
  \bibfield  {author} {\bibinfo {author} {\bibfnamefont {S.}~\bibnamefont
  {Aubry}}\ and\ \bibinfo {author} {\bibfnamefont {G.}~\bibnamefont
  {Andr\'{e}}},\ }\href@noop {} {\bibfield  {journal} {\bibinfo  {journal}
  {Ann. Israel Phys. Soc.}\ }\textbf {\bibinfo {volume} {3}},\ \bibinfo {pages}
  {133} (\bibinfo {year} {1980})}\BibitemShut {NoStop}%
\bibitem [{\citenamefont {Longhi}(2010)}]{Longhi2010PRA}%
  \BibitemOpen
  \bibfield  {author} {\bibinfo {author} {\bibfnamefont {S.}~\bibnamefont
  {Longhi}},\ }\href {https://doi.org/10.1103/PhysRevA.81.022102} {\bibfield
  {journal} {\bibinfo  {journal} {Phys. Rev. A}\ }\textbf {\bibinfo {volume}
  {81}},\ \bibinfo {pages} {022102} (\bibinfo {year} {2010})}\BibitemShut
  {NoStop}%
\bibitem [{\citenamefont {Shao}\ \emph {et~al.}(2022)\citenamefont {Shao},
  \citenamefont {Cai}, \citenamefont {Geng}, \citenamefont {Chen},\ and\
  \citenamefont {Xing}}]{Shao2022}%
  \BibitemOpen
  \bibfield  {author} {\bibinfo {author} {\bibfnamefont {K.}~\bibnamefont
  {Shao}}, \bibinfo {author} {\bibfnamefont {Z.-T.}\ \bibnamefont {Cai}},
  \bibinfo {author} {\bibfnamefont {H.}~\bibnamefont {Geng}}, \bibinfo {author}
  {\bibfnamefont {W.}~\bibnamefont {Chen}},\ and\ \bibinfo {author}
  {\bibfnamefont {D.~Y.}\ \bibnamefont {Xing}},\ }\href
  {https://doi.org/10.1103/PhysRevB.106.L081402} {\bibfield  {journal}
  {\bibinfo  {journal} {Phys. Rev. B}\ }\textbf {\bibinfo {volume} {106}},\
  \bibinfo {pages} {L081402} (\bibinfo {year} {2022})}\BibitemShut {NoStop}%
\bibitem [{\citenamefont {Longhi}(2019{\natexlab{a}})}]{Longhi2019}%
  \BibitemOpen
  \bibfield  {author} {\bibinfo {author} {\bibfnamefont {S.}~\bibnamefont
  {Longhi}},\ }\href {https://doi.org/10.1103/PhysRevLett.122.237601}
  {\bibfield  {journal} {\bibinfo  {journal} {Phys. Rev. Lett.}\ }\textbf
  {\bibinfo {volume} {122}},\ \bibinfo {pages} {237601} (\bibinfo {year}
  {2019}{\natexlab{a}})}\BibitemShut {NoStop}%
\bibitem [{\citenamefont {Jiang}\ \emph {et~al.}(2019)\citenamefont {Jiang},
  \citenamefont {Lang}, \citenamefont {Yang}, \citenamefont {Zhu},\ and\
  \citenamefont {Chen}}]{Jiang2019}%
  \BibitemOpen
  \bibfield  {author} {\bibinfo {author} {\bibfnamefont {H.}~\bibnamefont
  {Jiang}}, \bibinfo {author} {\bibfnamefont {L.-J.}\ \bibnamefont {Lang}},
  \bibinfo {author} {\bibfnamefont {C.}~\bibnamefont {Yang}}, \bibinfo {author}
  {\bibfnamefont {S.-L.}\ \bibnamefont {Zhu}},\ and\ \bibinfo {author}
  {\bibfnamefont {S.}~\bibnamefont {Chen}},\ }\href
  {https://doi.org/10.1103/physrevb.100.054301} {\bibfield  {journal} {\bibinfo
   {journal} {Phys. Rev. B}\ }\textbf {\bibinfo {volume} {100}},\ \bibinfo
  {pages} {054301} (\bibinfo {year} {2019})}\BibitemShut {NoStop}%
\bibitem [{\citenamefont {Liu}\ \emph {et~al.}(2021)\citenamefont {Liu},
  \citenamefont {Zhou},\ and\ \citenamefont {Chen}}]{LiuZhouChen2021}%
  \BibitemOpen
  \bibfield  {author} {\bibinfo {author} {\bibfnamefont {Y.}~\bibnamefont
  {Liu}}, \bibinfo {author} {\bibfnamefont {Q.}~\bibnamefont {Zhou}},\ and\
  \bibinfo {author} {\bibfnamefont {S.}~\bibnamefont {Chen}},\ }\href
  {https://doi.org/10.1103/physrevb.104.024201} {\bibfield  {journal} {\bibinfo
   {journal} {Phys. Rev. B}\ }\textbf {\bibinfo {volume} {104}},\ \bibinfo
  {pages} {024201} (\bibinfo {year} {2021})}\BibitemShut {NoStop}%
\bibitem [{\citenamefont {Chambers}(1965)}]{Chambers1965}%
  \BibitemOpen
  \bibfield  {author} {\bibinfo {author} {\bibfnamefont {W.~G.}\ \bibnamefont
  {Chambers}},\ }\href {https://doi.org/10.1103/PhysRev.140.A135} {\bibfield
  {journal} {\bibinfo  {journal} {Phys. Rev.}\ }\textbf {\bibinfo {volume}
  {140}},\ \bibinfo {pages} {A135} (\bibinfo {year} {1965})}\BibitemShut
  {NoStop}%
\bibitem [{\citenamefont {Molinari}(2008)}]{Molinari2008}%
  \BibitemOpen
  \bibfield  {author} {\bibinfo {author} {\bibfnamefont {L.~G.}\ \bibnamefont
  {Molinari}},\ }\href {https://doi.org/10.1016/j.laa.2008.06.015} {\bibfield
  {journal} {\bibinfo  {journal} {Linear Algebra Appl.}\ }\textbf {\bibinfo
  {volume} {429}},\ \bibinfo {pages} {2221} (\bibinfo {year}
  {2008})}\BibitemShut {NoStop}%
\bibitem [{\citenamefont {Jitomirskaya}\ and\ \citenamefont
  {Marx}(2012)}]{JitomirskayaMarx2012}%
  \BibitemOpen
  \bibfield  {author} {\bibinfo {author} {\bibfnamefont {S.}~\bibnamefont
  {Jitomirskaya}}\ and\ \bibinfo {author} {\bibfnamefont {C.~A.}\ \bibnamefont
  {Marx}},\ }\href {https://doi.org/10.1007/s00039-012-0179-2} {\bibfield
  {journal} {\bibinfo  {journal} {Geom. Funct. Anal.}\ }\textbf {\bibinfo
  {volume} {22}},\ \bibinfo {pages} {1407} (\bibinfo {year}
  {2012})}\BibitemShut {NoStop}%
\bibitem [{\citenamefont {Klopp}\ and\ \citenamefont
  {Oltman}(2026)}]{KloppOltman2026}%
  \BibitemOpen
  \bibfield  {author} {\bibinfo {author} {\bibfnamefont {F.}~\bibnamefont
  {Klopp}}\ and\ \bibinfo {author} {\bibfnamefont {I.}~\bibnamefont {Oltman}},\
  }\href@noop {} {\bibinfo {title} {The spectrum of the discrete {M}athieu
  operator with nonreal coupling}} (\bibinfo {year} {2026}),\ \Eprint
  {https://arxiv.org/abs/2610.27487} {arXiv:2610.27487} \BibitemShut {NoStop}%
\bibitem [{\citenamefont {Lu}\ and\ \citenamefont {You}(2024)}]{LuYou2024}%
  \BibitemOpen
  \bibfield  {author} {\bibinfo {author} {\bibfnamefont {H.}~\bibnamefont
  {Lu}}\ and\ \bibinfo {author} {\bibfnamefont {J.}~\bibnamefont {You}},\
  }\href {https://doi.org/10.1007/s11425-023-2202-8} {\bibfield  {journal}
  {\bibinfo  {journal} {Sci. China Math.}\ }\textbf {\bibinfo {volume} {67}},\
  \bibinfo {pages} {2753} (\bibinfo {year} {2024})}\BibitemShut {NoStop}%
\bibitem [{\citenamefont {Papanicolaou}(2021)}]{Papanicolaou2021}%
  \BibitemOpen
  \bibfield  {author} {\bibinfo {author} {\bibfnamefont {V.~G.}\ \bibnamefont
  {Papanicolaou}},\ }\href {https://doi.org/10.4171/jst/357} {\bibfield
  {journal} {\bibinfo  {journal} {J. Spectr. Theory}\ }\textbf {\bibinfo
  {volume} {11}},\ \bibinfo {pages} {781} (\bibinfo {year} {2021})}\BibitemShut
  {NoStop}%
\bibitem [{\citenamefont {Teschl}(2000)}]{Teschl2000}%
  \BibitemOpen
  \bibfield  {author} {\bibinfo {author} {\bibfnamefont {G.}~\bibnamefont
  {Teschl}},\ }\href@noop {} {\emph {\bibinfo {title} {Jacobi Operators and
  Completely Integrable Nonlinear Lattices}}},\ \bibinfo {series} {Mathematical
  Surveys and Monographs}, Vol.~\bibinfo {volume} {72}\ (\bibinfo  {publisher}
  {American Mathematical Society},\ \bibinfo {address} {Providence},\ \bibinfo
  {year} {2000})\BibitemShut {NoStop}%
\bibitem [{\citenamefont {Avila}\ and\ \citenamefont
  {Jitomirskaya}(2009)}]{AvilaJitomirskaya2009}%
  \BibitemOpen
  \bibfield  {author} {\bibinfo {author} {\bibfnamefont {A.}~\bibnamefont
  {Avila}}\ and\ \bibinfo {author} {\bibfnamefont {S.}~\bibnamefont
  {Jitomirskaya}},\ }\href {https://doi.org/10.4007/annals.2009.170.303}
  {\bibfield  {journal} {\bibinfo  {journal} {Ann. Math.}\ }\textbf {\bibinfo
  {volume} {170}},\ \bibinfo {pages} {303} (\bibinfo {year}
  {2009})}\BibitemShut {NoStop}%
\bibitem [{\citenamefont {Schwinger}(1960)}]{Schwinger1960}%
  \BibitemOpen
  \bibfield  {author} {\bibinfo {author} {\bibfnamefont {J.}~\bibnamefont
  {Schwinger}},\ }\href {https://doi.org/10.1073/pnas.46.4.570} {\bibfield
  {journal} {\bibinfo  {journal} {Proc. Natl. Acad. Sci. U.S.A.}\ }\textbf
  {\bibinfo {volume} {46}},\ \bibinfo {pages} {570} (\bibinfo {year}
  {1960})}\BibitemShut {NoStop}%
\bibitem [{\citenamefont {Maybee}\ \emph {et~al.}(1989)\citenamefont {Maybee},
  \citenamefont {Olesky}, \citenamefont {van~den Driessche},\ and\
  \citenamefont {Wiener}}]{Maybee1989}%
  \BibitemOpen
  \bibfield  {author} {\bibinfo {author} {\bibfnamefont {J.~S.}\ \bibnamefont
  {Maybee}}, \bibinfo {author} {\bibfnamefont {D.~D.}\ \bibnamefont {Olesky}},
  \bibinfo {author} {\bibfnamefont {P.}~\bibnamefont {van~den Driessche}},\
  and\ \bibinfo {author} {\bibfnamefont {G.}~\bibnamefont {Wiener}},\ }\href
  {https://doi.org/10.1137/0610036} {\bibfield  {journal} {\bibinfo  {journal}
  {SIAM J. Matrix Anal. Appl.}\ }\textbf {\bibinfo {volume} {10}},\ \bibinfo
  {pages} {500} (\bibinfo {year} {1989})}\BibitemShut {NoStop}%
\bibitem [{\citenamefont {Molinari}(1998)}]{Molinari1998}%
  \BibitemOpen
  \bibfield  {author} {\bibinfo {author} {\bibfnamefont {L.}~\bibnamefont
  {Molinari}},\ }\href {https://doi.org/10.1088/0305-4470/31/42/014} {\bibfield
   {journal} {\bibinfo  {journal} {J. Phys. A: Math. Gen.}\ }\textbf {\bibinfo
  {volume} {31}},\ \bibinfo {pages} {8553} (\bibinfo {year}
  {1998})}\BibitemShut {NoStop}%
\bibitem [{\citenamefont {Hopkins}\ and\ \citenamefont {K{\i}l{\i}{\c
  c}}(2018)}]{HopkinsKilic2018}%
  \BibitemOpen
  \bibfield  {author} {\bibinfo {author} {\bibfnamefont {T.}~\bibnamefont
  {Hopkins}}\ and\ \bibinfo {author} {\bibfnamefont {E.}~\bibnamefont
  {K{\i}l{\i}{\c c}}},\ }\href {https://doi.org/10.1016/j.cam.2017.11.038}
  {\bibfield  {journal} {\bibinfo  {journal} {J. Comput. Appl. Math.}\ }\textbf
  {\bibinfo {volume} {335}},\ \bibinfo {pages} {207} (\bibinfo {year}
  {2018})}\BibitemShut {NoStop}%
\bibitem [{\citenamefont {El-Shehawey}\ \emph {et~al.}(2008)\citenamefont
  {El-Shehawey}, \citenamefont {El-Shreef},\ and\ \citenamefont
  {Al-Henawy}}]{ElShehawey2008}%
  \BibitemOpen
  \bibfield  {author} {\bibinfo {author} {\bibfnamefont {M.~A.}\ \bibnamefont
  {El-Shehawey}}, \bibinfo {author} {\bibfnamefont {G.~A.}\ \bibnamefont
  {El-Shreef}},\ and\ \bibinfo {author} {\bibfnamefont {A.~S.}\ \bibnamefont
  {Al-Henawy}},\ }\href {https://doi.org/10.1016/j.jmaa.2008.04.002} {\bibfield
   {journal} {\bibinfo  {journal} {J. Math. Anal. Appl.}\ }\textbf {\bibinfo
  {volume} {345}},\ \bibinfo {pages} {123} (\bibinfo {year}
  {2008})}\BibitemShut {NoStop}%
\bibitem [{\citenamefont {Matveenko}\ and\ \citenamefont
  {Ouvry}(2014)}]{MatveenkoOuvry2014}%
  \BibitemOpen
  \bibfield  {author} {\bibinfo {author} {\bibfnamefont {S.}~\bibnamefont
  {Matveenko}}\ and\ \bibinfo {author} {\bibfnamefont {S.}~\bibnamefont
  {Ouvry}},\ }\href {https://doi.org/10.1088/1751-8113/47/18/185001} {\bibfield
   {journal} {\bibinfo  {journal} {J. Phys. A: Math. Theor.}\ }\textbf
  {\bibinfo {volume} {47}},\ \bibinfo {pages} {185001} (\bibinfo {year}
  {2014})}\BibitemShut {NoStop}%
\bibitem [{\citenamefont {Longhi}(2019{\natexlab{b}})}]{Longhi2019PRB}%
  \BibitemOpen
  \bibfield  {author} {\bibinfo {author} {\bibfnamefont {S.}~\bibnamefont
  {Longhi}},\ }\href {https://doi.org/10.1103/physrevb.100.125157} {\bibfield
  {journal} {\bibinfo  {journal} {Phys. Rev. B}\ }\textbf {\bibinfo {volume}
  {100}},\ \bibinfo {pages} {125157} (\bibinfo {year}
  {2019}{\natexlab{b}})}\BibitemShut {NoStop}%
\bibitem [{\citenamefont {Erdo\u{g}an}\ and\ \citenamefont
  {Haque}(2026)}]{Erdogan2026}%
  \BibitemOpen
  \bibfield  {author} {\bibinfo {author} {\bibfnamefont {Y.~H.}\ \bibnamefont
  {Erdo\u{g}an}}\ and\ \bibinfo {author} {\bibfnamefont {M.}~\bibnamefont
  {Haque}},\ }\href {https://doi.org/10.1103/7k75-b88l} {\bibfield  {journal}
  {\bibinfo  {journal} {Phys. Rev. A}\ }\textbf {\bibinfo {volume} {113}},\
  \bibinfo {pages} {012222} (\bibinfo {year} {2026})}\BibitemShut {NoStop}%
\bibitem [{\citenamefont {Li}\ \emph {et~al.}(2026)\citenamefont {Li},
  \citenamefont {Cai}, \citenamefont {Wang}, \citenamefont {Shimomura},
  \citenamefont {Lu}, \citenamefont {Yang}, \citenamefont {Sato},\ and\
  \citenamefont {Ma}}]{Li2026NatPhys}%
  \BibitemOpen
  \bibfield  {author} {\bibinfo {author} {\bibfnamefont {Z.}~\bibnamefont
  {Li}}, \bibinfo {author} {\bibfnamefont {R.}~\bibnamefont {Cai}}, \bibinfo
  {author} {\bibfnamefont {X.}~\bibnamefont {Wang}}, \bibinfo {author}
  {\bibfnamefont {K.}~\bibnamefont {Shimomura}}, \bibinfo {author}
  {\bibfnamefont {C.}~\bibnamefont {Lu}}, \bibinfo {author} {\bibfnamefont
  {Z.}~\bibnamefont {Yang}}, \bibinfo {author} {\bibfnamefont {M.}~\bibnamefont
  {Sato}},\ and\ \bibinfo {author} {\bibfnamefont {G.}~\bibnamefont {Ma}},\
  }\href {https://doi.org/10.1038/s41567-026-03259-7} {\bibfield  {journal}
  {\bibinfo  {journal} {Nat. Phys.}\ }\textbf {\bibinfo {volume} {22}},\
  \bibinfo {pages} {962} (\bibinfo {year} {2026})}\BibitemShut {NoStop}%
\bibitem [{\citenamefont {Thouless}\ \emph {et~al.}(1982)\citenamefont
  {Thouless}, \citenamefont {Kohmoto}, \citenamefont {Nightingale},\ and\
  \citenamefont {den Nijs}}]{TKNN1982}%
  \BibitemOpen
  \bibfield  {author} {\bibinfo {author} {\bibfnamefont {D.~J.}\ \bibnamefont
  {Thouless}}, \bibinfo {author} {\bibfnamefont {M.}~\bibnamefont {Kohmoto}},
  \bibinfo {author} {\bibfnamefont {M.~P.}\ \bibnamefont {Nightingale}},\ and\
  \bibinfo {author} {\bibfnamefont {M.}~\bibnamefont {den Nijs}},\ }\href
  {https://doi.org/10.1103/PhysRevLett.49.405} {\bibfield  {journal} {\bibinfo
  {journal} {Phys. Rev. Lett.}\ }\textbf {\bibinfo {volume} {49}},\ \bibinfo
  {pages} {405} (\bibinfo {year} {1982})}\BibitemShut {NoStop}%
\bibitem [{\citenamefont {Nixon}\ \emph {et~al.}(2012)\citenamefont {Nixon},
  \citenamefont {Ge},\ and\ \citenamefont {Yang}}]{Nixon2012}%
  \BibitemOpen
  \bibfield  {author} {\bibinfo {author} {\bibfnamefont {S.}~\bibnamefont
  {Nixon}}, \bibinfo {author} {\bibfnamefont {L.}~\bibnamefont {Ge}},\ and\
  \bibinfo {author} {\bibfnamefont {J.}~\bibnamefont {Yang}},\ }\href
  {https://doi.org/10.1103/PhysRevA.85.023822} {\bibfield  {journal} {\bibinfo
  {journal} {Phys. Rev. A}\ }\textbf {\bibinfo {volume} {85}},\ \bibinfo
  {pages} {023822} (\bibinfo {year} {2012})}\BibitemShut {NoStop}%
\bibitem [{\citenamefont {Longhi}(2025)}]{Longhi2025}%
  \BibitemOpen
  \bibfield  {author} {\bibinfo {author} {\bibfnamefont {S.}~\bibnamefont
  {Longhi}},\ }\href {https://doi.org/10.1103/79bw-dk58} {\bibfield  {journal}
  {\bibinfo  {journal} {Phys. Rev. B}\ }\textbf {\bibinfo {volume} {112}},\
  \bibinfo {pages} {214208} (\bibinfo {year} {2025})}\BibitemShut {NoStop}%
\bibitem [{\citenamefont {Liu}\ \emph {et~al.}(2022)\citenamefont {Liu},
  \citenamefont {Li}, \citenamefont {Chen}, \citenamefont {Tang}, \citenamefont
  {Chen}, \citenamefont {Liang}, \citenamefont {Ma},\ and\ \citenamefont
  {Cheng}}]{Liu2022PRL}%
  \BibitemOpen
  \bibfield  {author} {\bibinfo {author} {\bibfnamefont {J.-J.}\ \bibnamefont
  {Liu}}, \bibinfo {author} {\bibfnamefont {Z.-W.}\ \bibnamefont {Li}},
  \bibinfo {author} {\bibfnamefont {Z.-G.}\ \bibnamefont {Chen}}, \bibinfo
  {author} {\bibfnamefont {W.}~\bibnamefont {Tang}}, \bibinfo {author}
  {\bibfnamefont {A.}~\bibnamefont {Chen}}, \bibinfo {author} {\bibfnamefont
  {B.}~\bibnamefont {Liang}}, \bibinfo {author} {\bibfnamefont
  {G.}~\bibnamefont {Ma}},\ and\ \bibinfo {author} {\bibfnamefont {J.-C.}\
  \bibnamefont {Cheng}},\ }\href
  {https://doi.org/10.1103/PhysRevLett.129.084301} {\bibfield  {journal}
  {\bibinfo  {journal} {Phys. Rev. Lett.}\ }\textbf {\bibinfo {volume} {129}},\
  \bibinfo {pages} {084301} (\bibinfo {year} {2022})}\BibitemShut {NoStop}%
\bibitem [{\citenamefont {Wanjura}\ \emph {et~al.}(2021)\citenamefont
  {Wanjura}, \citenamefont {Brunelli},\ and\ \citenamefont
  {Nunnenkamp}}]{Wanjura2021}%
  \BibitemOpen
  \bibfield  {author} {\bibinfo {author} {\bibfnamefont {C.~C.}\ \bibnamefont
  {Wanjura}}, \bibinfo {author} {\bibfnamefont {M.}~\bibnamefont {Brunelli}},\
  and\ \bibinfo {author} {\bibfnamefont {A.}~\bibnamefont {Nunnenkamp}},\
  }\href {https://doi.org/10.1103/PhysRevLett.127.213601} {\bibfield  {journal}
  {\bibinfo  {journal} {Phys. Rev. Lett.}\ }\textbf {\bibinfo {volume} {127}},\
  \bibinfo {pages} {213601} (\bibinfo {year} {2021})}\BibitemShut {NoStop}%
\bibitem [{\citenamefont {Cheng}\ \emph
  {et~al.}(2026{\natexlab{a}})\citenamefont {Cheng}, \citenamefont {Qu},
  \citenamefont {Yang}, \citenamefont {Chen},\ and\ \citenamefont
  {Zhang}}]{Cheng2026Disorder}%
  \BibitemOpen
  \bibfield  {author} {\bibinfo {author} {\bibfnamefont {X.}~\bibnamefont
  {Cheng}}, \bibinfo {author} {\bibfnamefont {T.}~\bibnamefont {Qu}}, \bibinfo
  {author} {\bibfnamefont {Y.}~\bibnamefont {Yang}}, \bibinfo {author}
  {\bibfnamefont {J.}~\bibnamefont {Chen}},\ and\ \bibinfo {author}
  {\bibfnamefont {L.}~\bibnamefont {Zhang}},\ }\href
  {https://doi.org/10.1103/x4vq-rlp5} {\bibfield  {journal} {\bibinfo
  {journal} {Phys. Rev. B}\ }\textbf {\bibinfo {volume} {113}},\ \bibinfo
  {pages} {024203} (\bibinfo {year} {2026}{\natexlab{a}})}\BibitemShut
  {NoStop}%
\bibitem [{\citenamefont {Ji}\ \emph {et~al.}(2023)\citenamefont {Ji},
  \citenamefont {Zhong}, \citenamefont {Ge}, \citenamefont {Beaudoin},
  \citenamefont {Sagnes}, \citenamefont {Raineri}, \citenamefont {El-Ganainy},\
  and\ \citenamefont {Yacomotti}}]{Ji2023NatComm}%
  \BibitemOpen
  \bibfield  {author} {\bibinfo {author} {\bibfnamefont {K.}~\bibnamefont
  {Ji}}, \bibinfo {author} {\bibfnamefont {Q.}~\bibnamefont {Zhong}}, \bibinfo
  {author} {\bibfnamefont {L.}~\bibnamefont {Ge}}, \bibinfo {author}
  {\bibfnamefont {G.}~\bibnamefont {Beaudoin}}, \bibinfo {author}
  {\bibfnamefont {I.}~\bibnamefont {Sagnes}}, \bibinfo {author} {\bibfnamefont
  {F.}~\bibnamefont {Raineri}}, \bibinfo {author} {\bibfnamefont
  {R.}~\bibnamefont {El-Ganainy}},\ and\ \bibinfo {author} {\bibfnamefont
  {A.~M.}\ \bibnamefont {Yacomotti}},\ }\href
  {https://doi.org/10.1038/s41467-023-43874-z} {\bibfield  {journal} {\bibinfo
  {journal} {Nat. Commun.}\ }\textbf {\bibinfo {volume} {14}},\ \bibinfo
  {pages} {8304} (\bibinfo {year} {2023})}\BibitemShut {NoStop}%
\bibitem [{\citenamefont {Darcie}\ and\ \citenamefont
  {Aitchison}(2025)}]{Darcie2025PRA}%
  \BibitemOpen
  \bibfield  {author} {\bibinfo {author} {\bibfnamefont {T.}~\bibnamefont
  {Darcie}}\ and\ \bibinfo {author} {\bibfnamefont {J.~S.}\ \bibnamefont
  {Aitchison}},\ }\href {https://doi.org/10.1103/PhysRevA.111.033517}
  {\bibfield  {journal} {\bibinfo  {journal} {Phys. Rev. A}\ }\textbf {\bibinfo
  {volume} {111}},\ \bibinfo {pages} {033517} (\bibinfo {year}
  {2025})}\BibitemShut {NoStop}%
\bibitem [{\citenamefont {Soleymani}\ \emph {et~al.}(2022)\citenamefont
  {Soleymani}, \citenamefont {Zhong}, \citenamefont {Mokim}, \citenamefont
  {Rotter}, \citenamefont {El-Ganainy},\ and\ \citenamefont
  {{\"O}zdemir}}]{Soleymani2022}%
  \BibitemOpen
  \bibfield  {author} {\bibinfo {author} {\bibfnamefont {S.}~\bibnamefont
  {Soleymani}}, \bibinfo {author} {\bibfnamefont {Q.}~\bibnamefont {Zhong}},
  \bibinfo {author} {\bibfnamefont {M.}~\bibnamefont {Mokim}}, \bibinfo
  {author} {\bibfnamefont {S.}~\bibnamefont {Rotter}}, \bibinfo {author}
  {\bibfnamefont {R.}~\bibnamefont {El-Ganainy}},\ and\ \bibinfo {author}
  {\bibfnamefont {{\c S}.~K.}\ \bibnamefont {{\"O}zdemir}},\ }\href
  {https://doi.org/10.1038/s41467-022-27990-w} {\bibfield  {journal} {\bibinfo
  {journal} {Nat. Commun.}\ }\textbf {\bibinfo {volume} {13}},\ \bibinfo
  {pages} {599} (\bibinfo {year} {2022})}\BibitemShut {NoStop}%
\bibitem [{\citenamefont {Helbig}\ \emph {et~al.}(2020)\citenamefont {Helbig},
  \citenamefont {Hofmann}, \citenamefont {Imhof}, \citenamefont {Abdelghany},
  \citenamefont {Kiessling}, \citenamefont {Molenkamp}, \citenamefont {Lee},
  \citenamefont {Szameit}, \citenamefont {Greiter},\ and\ \citenamefont
  {Thomale}}]{Helbig2020}%
  \BibitemOpen
  \bibfield  {author} {\bibinfo {author} {\bibfnamefont {T.}~\bibnamefont
  {Helbig}}, \bibinfo {author} {\bibfnamefont {T.}~\bibnamefont {Hofmann}},
  \bibinfo {author} {\bibfnamefont {S.}~\bibnamefont {Imhof}}, \bibinfo
  {author} {\bibfnamefont {M.}~\bibnamefont {Abdelghany}}, \bibinfo {author}
  {\bibfnamefont {T.}~\bibnamefont {Kiessling}}, \bibinfo {author}
  {\bibfnamefont {L.~W.}\ \bibnamefont {Molenkamp}}, \bibinfo {author}
  {\bibfnamefont {C.~H.}\ \bibnamefont {Lee}}, \bibinfo {author} {\bibfnamefont
  {A.}~\bibnamefont {Szameit}}, \bibinfo {author} {\bibfnamefont
  {M.}~\bibnamefont {Greiter}},\ and\ \bibinfo {author} {\bibfnamefont
  {R.}~\bibnamefont {Thomale}},\ }\href
  {https://doi.org/10.1038/s41567-020-0922-9} {\bibfield  {journal} {\bibinfo
  {journal} {Nat. Phys.}\ }\textbf {\bibinfo {volume} {16}},\ \bibinfo {pages}
  {747} (\bibinfo {year} {2020})}\BibitemShut {NoStop}%
\bibitem [{\citenamefont {Zhang}\ \emph {et~al.}(2024)\citenamefont {Zhang},
  \citenamefont {Wu}, \citenamefont {Yan}, \citenamefont {Liu}, \citenamefont
  {Wang},\ and\ \citenamefont {Chen}}]{Zhang2024NatComm}%
  \BibitemOpen
  \bibfield  {author} {\bibinfo {author} {\bibfnamefont {X.}~\bibnamefont
  {Zhang}}, \bibinfo {author} {\bibfnamefont {C.}~\bibnamefont {Wu}}, \bibinfo
  {author} {\bibfnamefont {M.}~\bibnamefont {Yan}}, \bibinfo {author}
  {\bibfnamefont {N.}~\bibnamefont {Liu}}, \bibinfo {author} {\bibfnamefont
  {Z.}~\bibnamefont {Wang}},\ and\ \bibinfo {author} {\bibfnamefont
  {G.}~\bibnamefont {Chen}},\ }\href
  {https://doi.org/10.1038/s41467-024-46122-0} {\bibfield  {journal} {\bibinfo
  {journal} {Nat. Commun.}\ }\textbf {\bibinfo {volume} {15}},\ \bibinfo
  {pages} {1798} (\bibinfo {year} {2024})}\BibitemShut {NoStop}%
\bibitem [{\citenamefont {Zhao}\ \emph {et~al.}(2024)\citenamefont {Zhao},
  \citenamefont {Zhang}, \citenamefont {Gao}, \citenamefont {Peng},
  \citenamefont {Kou}, \citenamefont {Lu}, \citenamefont {El-Ganainy},
  \citenamefont {{\"O}zdemir},\ and\ \citenamefont {Zhong}}]{Zhao2024NatComm}%
  \BibitemOpen
  \bibfield  {author} {\bibinfo {author} {\bibfnamefont {W.}~\bibnamefont
  {Zhao}}, \bibinfo {author} {\bibfnamefont {Y.}~\bibnamefont {Zhang}},
  \bibinfo {author} {\bibfnamefont {Z.}~\bibnamefont {Gao}}, \bibinfo {author}
  {\bibfnamefont {D.}~\bibnamefont {Peng}}, \bibinfo {author} {\bibfnamefont
  {J.}~\bibnamefont {Kou}}, \bibinfo {author} {\bibfnamefont {Y.}~\bibnamefont
  {Lu}}, \bibinfo {author} {\bibfnamefont {R.}~\bibnamefont {El-Ganainy}},
  \bibinfo {author} {\bibfnamefont {{\c S}.~K.}\ \bibnamefont {{\"O}zdemir}},\
  and\ \bibinfo {author} {\bibfnamefont {Q.}~\bibnamefont {Zhong}},\ }\href
  {https://doi.org/10.1038/s41467-024-53929-4} {\bibfield  {journal} {\bibinfo
  {journal} {Nat. Commun.}\ }\textbf {\bibinfo {volume} {15}},\ \bibinfo
  {pages} {9907} (\bibinfo {year} {2024})}\BibitemShut {NoStop}%
\bibitem [{\citenamefont {Wang}\ \emph {et~al.}(2021)\citenamefont {Wang},
  \citenamefont {Dutt}, \citenamefont {Yang}, \citenamefont {Wojcik},
  \citenamefont {Vu\v{c}kovi\'c},\ and\ \citenamefont {Fan}}]{WangScience2021}%
  \BibitemOpen
  \bibfield  {author} {\bibinfo {author} {\bibfnamefont {K.}~\bibnamefont
  {Wang}}, \bibinfo {author} {\bibfnamefont {A.}~\bibnamefont {Dutt}}, \bibinfo
  {author} {\bibfnamefont {K.~Y.}\ \bibnamefont {Yang}}, \bibinfo {author}
  {\bibfnamefont {C.~C.}\ \bibnamefont {Wojcik}}, \bibinfo {author}
  {\bibfnamefont {J.}~\bibnamefont {Vu\v{c}kovi\'c}},\ and\ \bibinfo {author}
  {\bibfnamefont {S.}~\bibnamefont {Fan}},\ }\href
  {https://doi.org/10.1126/science.abf6568} {\bibfield  {journal} {\bibinfo
  {journal} {Science}\ }\textbf {\bibinfo {volume} {371}},\ \bibinfo {pages}
  {1240} (\bibinfo {year} {2021})}\BibitemShut {NoStop}%
\bibitem [{\citenamefont {Cheng}\ \emph
  {et~al.}(2026{\natexlab{b}})\citenamefont {Cheng}, \citenamefont {Wang},
  \citenamefont {Zhong}, \citenamefont {Lustig}, \citenamefont
  {Roques-Carmes},\ and\ \citenamefont {Fan}}]{Cheng2026SciAdv}%
  \BibitemOpen
  \bibfield  {author} {\bibinfo {author} {\bibfnamefont {D.}~\bibnamefont
  {Cheng}}, \bibinfo {author} {\bibfnamefont {H.}~\bibnamefont {Wang}},
  \bibinfo {author} {\bibfnamefont {J.}~\bibnamefont {Zhong}}, \bibinfo
  {author} {\bibfnamefont {E.}~\bibnamefont {Lustig}}, \bibinfo {author}
  {\bibfnamefont {C.}~\bibnamefont {Roques-Carmes}},\ and\ \bibinfo {author}
  {\bibfnamefont {S.}~\bibnamefont {Fan}},\ }\href
  {https://doi.org/10.1126/sciadv.aec8239} {\bibfield  {journal} {\bibinfo
  {journal} {Sci. Adv.}\ }\textbf {\bibinfo {volume} {12}},\ \bibinfo {pages}
  {eaec8239} (\bibinfo {year} {2026}{\natexlab{b}})}\BibitemShut {NoStop}%
\bibitem [{\citenamefont {van Mouche}(1989)}]{vanMouche1989}%
  \BibitemOpen
  \bibfield  {author} {\bibinfo {author} {\bibfnamefont {P.}~\bibnamefont {van
  Mouche}},\ }\href {https://doi.org/10.1007/BF01221406} {\bibfield  {journal}
  {\bibinfo  {journal} {Commun. Math. Phys.}\ }\textbf {\bibinfo {volume}
  {122}},\ \bibinfo {pages} {23} (\bibinfo {year} {1989})}\BibitemShut
  {NoStop}%
\bibitem [{\citenamefont {Choi}\ \emph {et~al.}(1990)\citenamefont {Choi},
  \citenamefont {Elliott},\ and\ \citenamefont {Yui}}]{ChoiElliottYui1990}%
  \BibitemOpen
  \bibfield  {author} {\bibinfo {author} {\bibfnamefont {M.-D.}\ \bibnamefont
  {Choi}}, \bibinfo {author} {\bibfnamefont {G.~A.}\ \bibnamefont {Elliott}},\
  and\ \bibinfo {author} {\bibfnamefont {N.}~\bibnamefont {Yui}},\ }\href
  {https://doi.org/10.1007/BF01234419} {\bibfield  {journal} {\bibinfo
  {journal} {Invent. Math.}\ }\textbf {\bibinfo {volume} {99}},\ \bibinfo
  {pages} {225} (\bibinfo {year} {1990})}\BibitemShut {NoStop}%
\bibitem [{\citenamefont {Spiridonov}\ and\ \citenamefont
  {Zhedanov}(1996)}]{SpiridonovZhedanov1996}%
  \BibitemOpen
  \bibfield  {author} {\bibinfo {author} {\bibfnamefont {V.}~\bibnamefont
  {Spiridonov}}\ and\ \bibinfo {author} {\bibfnamefont {A.}~\bibnamefont
  {Zhedanov}},\ }\href {https://doi.org/10.1007/bf00416020} {\bibfield
  {journal} {\bibinfo  {journal} {Lett. Math. Phys.}\ }\textbf {\bibinfo
  {volume} {37}},\ \bibinfo {pages} {173} (\bibinfo {year} {1996})}\BibitemShut
  {NoStop}%
\bibitem [{\citenamefont {Cazares}\ and\ \citenamefont {van
  Diejen}(2025)}]{CazaresVanDiejen2025}%
  \BibitemOpen
  \bibfield  {author} {\bibinfo {author} {\bibfnamefont {A.}~\bibnamefont
  {Cazares}}\ and\ \bibinfo {author} {\bibfnamefont {J.~F.}\ \bibnamefont {van
  Diejen}},\ }\href {https://doi.org/10.1007/s11005-025-02022-y} {\bibfield
  {journal} {\bibinfo  {journal} {Lett. Math. Phys.}\ }\textbf {\bibinfo
  {volume} {115}},\ \bibinfo {pages} {127} (\bibinfo {year}
  {2025})}\BibitemShut {NoStop}%
\end{thebibliography}
\end{document}